\documentclass[lineno]{JFM-FLM_Au}

\newcommand\thefont{\expandafter\string\the\font}
\usepackage{graphicx}
\usepackage{layouts}

\usepackage{makecell}

\lefttitle{J. Mol, P. M. Bayle, M. Duran-Matute and T. S. van den Bremer}
\righttitle{Journal of Fluid Mechanics}

\title{A laboratory study of the depth-resolved wave-induced mean flow in a rotating frame}
\author{J. Mol\aff{1},
  P. M. Bayle\aff{1},
  M. Duran-Matute\aff{2}
 \and T. S. van den Bremer\aff{1}}

\affiliation{\aff{1}Faculty of Civil Engineering and Geosciences, Delft University of Technology, 2628 CD Delft, The Netherlands
\aff{2}Department of Applied Physics and Science Education, Eindhoven University of Technology, P.O. Box 513, 5600 MB Eindhoven, the Netherlands}

\corresau{J. Mol, \email{j.mol@tudelft.nl}}

\begin{document}
\nolinenumbers
\maketitle

\begin{abstract}
On a rotating Earth, wave-induced transport results from the Stokes drift in the direction of wave propagation together with an Eulerian-mean current arising due to the Earth’s rotation. Because of its importance for the distribution of pollutants, nutrients and plankton, several theoretical models have been developed. However, their predictions of the wave-induced drift at depth have not yet been verified experimentally. Hence, we conducted laboratory experiments to study the wave-induced drift over the entire water column in a rotating wave flume for intermediate water-depth conditions. Under rotation, the drift velocity shows (near-)inertial oscillations at every depth in the interior of the fluid with a mean that is greatly reduced compared to the non-rotating case, as predicted by theory. Without rotation, the Stokes drift is balanced by a depth-uniform return flow to ensure a zero net horizontal mass flux. This return flow also plays a crucial role in determining the magnitude of the inertial oscillations. We extend existing theoretical models by including the depth-uniform return flow in the initial condition and find good agreement for short times (one inertial period) but not for long times (many inertial periods) when damping of the inertial oscillations dominates. These findings highlight the role of (non-wave-driven) background currents in determining the amplitude of wave-driven inertial oscillations.
\end{abstract}




\section{Introduction}

Accurate prediction of particle transport in the world’s oceans and seas is central to a wide range of applications, including pollution monitoring and mitigation (e.g. microplastics; \citealp{DiBenedetto_2025}), as well as the prediction of nutrient \citep{Gruber_etal_2011} and plankton \citep{Nooteboom_etal_2019} distributions. In many cases, this requires an understanding of the transport throughout the water column, rather than at the surface alone.

A significant part of the total transport of the ocean is due to surface gravity waves \citep{vanSebille_etal_2020, Sutherland_2023, Moulton_etal_2023}. Waves transport particles with the Lagrangian-mean velocity, $\overline{\boldsymbol{u}}_L$, which consists of a net drift in the direction of wave propagation, known as Stokes drift $\mathbf{u}_S$ \citep{Stokes_1847, vandenBremer_Breivik_2017}, and a wave-induced Eulerian-mean velocity $\overline{\boldsymbol{u}}_E$, such that 
\begin{linenomath*}
\begin{equation}
\label{eq:Lagrangian_Eulerian}
    \overline{\boldsymbol{u}}_L = \boldsymbol{u}_{S} + \overline{\boldsymbol{u}}_E,
\end{equation}
\end{linenomath*}
where $\overline{\{\}}$ denotes a wave average. A wave-induced Eulerian-mean velocity can arise in several circumstances and includes the return flow in finite domains such as wave flumes \citep{vandenBremer_Breivik_2017} or near coast, where it is known as the undertow \citep{Svendsen_1984}, the return flow under wave groups \citep{Longuet-Higgins_Stewart_1962, Calvert_etal_2019}, (viscous) boundary-layer streaming \citep{Longuet-Higgins_1953} and the `anti-Stokes' flow due to a background rotation \citep{Hasselmann_1970}. 

Due to the Earth's rotation, the wave-driven Lagrangian-mean flow exhibits inertial oscillations as a result of the Eulerian-mean velocity generated by the Coriolis--Stokes force \citep{Hasselmann_1970}. When averaged over an inertial period, the inviscid Eulerian-mean velocity has the same vertical structure as the Stokes drift but with opposite sign, and is therefore also referred to as the anti-Stokes drift. Hence, the corresponding inviscid Lagrangian-mean velocity is zero throughout the water column \citep{Ursell_1950, Hasselmann_1970}. Subsequent work has incorporated the effects of viscosity and time-dependent wave forcing \citep{Madsen_1978, Weber_1983_attenuated, Weber_1983_steady, Xu_Bowen_1994, Higgins_etal_2020, preprint_theory}. However, since these theoretical models are developed to model the open ocean, they do not account for the return flow that occurs in wave-flume experiments to satisfy mass conservation \citep{Grue_Kolaas_2017, Paprota_etal_2016}. In \S \ref{sec:theory}, we review relevant existing theory and present an extension to make it suitable for comparison to our laboratory experiments by incorporating the effects of a depth-uniform return flow.

The importance of the Earth's rotation for wave-induced drift in global particle tracking simulations has recently been demonstrated by \cite{Cunningham_etal_2022}. Using the theoretical model by \cite{Higgins_etal_2020}, they showed that the addition of the wave-induced Eulerian-mean velocity has a significant impact on the distribution of floating marine litter. Alternatively, the wave-induced Eulerian-mean current can be included by using a fully coupled wave--ocean model \citep{Drivdal_etal_2014, Breivik_etal_2015, Ruhs_etal_2024}. \cite{Ruhs_etal_2024} emphasize the importance of accounting for both the Stokes drift and wave-driven Eulerian current in simulations because both can have a considerable effect on surface particle dispersal. 

Additional indications of the influence of the Earth's rotation on wave-induced drift have been provided by the analysis of field measurements. \cite{Lentz_etal_2008} showed that a balance between the Coriolis and Coriolis--Stokes forces can explain their observations of Eulerian-mean velocity profiles with a vertical structure similar to the Stokes drift but with opposite direction (i.e., an anti-Stokes profile) on the inner continental shelf. For field measurements in northern Norway, \cite{Rohrs_etal_2012} showed that the magnitude of the wave-induced Coriolis--Stokes force is similar to that of the Coriolis force. 

Recently, \cite{Mol_2025} conducted the first laboratory experiments that observed wave-induced drift in a rotating frame. They measured the trajectories of floating spheres in a purpose-built 2-m-long wave flume on a rotating table. Rotation caused the mean surface drift induced by deep-water waves to deflect to the right of the wave direction (counterclockwise rotation) and to decrease in magnitude. An increase in the rotation rate led to a decrease in the drift velocity in line with theory. The magnitude of the drift velocity was larger than predicted by the steady models of \cite{Madsen_1978} and \cite{Weber_1983_steady}. Using the unsteady model of \cite{Higgins_etal_2020} improved the agreement by accounting for the time variation in the drift velocity (and thus for the partial sampling of inertial oscillations in finite-flume width experiments). Additionally, \cite{Mol_2025} observed inertial oscillations in the particle trajectories. However, these measurements were restricted to the surface, and theoretical predictions of the effects of rotation on wave-induced drift at depth have not yet been validated experimentally. In the field, the vertically integrated transport in the near-surface region is often more reliably measured than the drift at a specific depth in the case of the wind-driven Ekman spiral \citep{Lenn_Chereskin_2009}. Accurate prediction of transport in the ocean therefore requires an understanding of the drift at depth. 

To investigate the vertical structure of the (mean) flow beneath waves, advanced camera-based measurement techniques have proven to be valuable. For wave groups, Particle Tracking Velocimetry (PTV) measurements have shown that the horizontal drift profile consists of the Stokes drift and a wave-induced Eulerian-mean return flow driven by the spatial variation in wave amplitude associated with the group \citep{vandenBremer_etal_2019, Calvert_etal_2019}. The velocity profiles beneath regular waves measured with Particle Image Velocimetry (PIV) by \cite{Paprota_etal_2016} and with PTV by \cite{Grue_Kolaas_2017} showed good agreement with inviscid theory in the interior of the fluid. Near the surface and the bottom, \cite{Grue_Kolaas_2017} observed an enhanced drift velocity compared to inviscid theory. However, these studies did not investigate the long-term evolution of the velocity profile. Using PIV, \cite{Ellingsen_etal_2026} measured an Eulerian-mean flow induced by the interaction between (actively-generated) turbulence and waves, which partially cancelled the Stokes drift. Because of the two-dimensional nature of the flow in these studies, the velocities were measured in a vertical plane illuminated by an LED or laser sheet. However, in a rotating reference frame, the wave-induced motion consists of inertial oscillations in the horizontal plane in addition to the wave orbital motion in the vertical plane. Capturing this motion therefore requires fully three-dimensional (3D) measurements.

In the present paper, we investigate the transport induced by regular non-breaking surface-gravity waves in finite-depth water subjected to background rotation. To study these effects, we have developed a dedicated laboratory facility that places a wave flume on a rotating table \citep{Bayle_etal_2025}. The Lagrangian-mean velocity over the entire water column is obtained using 3D PTV. We determine the vertical structure and time dependence of the drift profiles under rotation for different relative water depths. We also obtain measurements of small drifters floating on the surface \citep[as in][]{Mol_2025} for the same experimental conditions. We extend the inviscid model of \cite{Hasselmann_1970} and the viscous model of \cite{preprint_theory} to account for the presence of a depth-uniform return flow and compare the resulting predictions with the experimental results. 

The paper is structured as follows. In \S \ref{sec:theory}, we review the relevant existing theoretical models and introduce modified inviscid and viscous models that incorporate the return flow arising in wave-flume experiments in the initial condition. The experimental setup and measurement procedure are described in \S \ref{sec:method}. In \S \ref{sec:exp_non_rot}, we first present the results of the experiments without rotation. The results of the experiments with background rotation are then presented in \S \ref{sec:exp_rot}, where the measurements are compared with the modified theoretical models. Finally, the conclusions are presented in \S \ref{sec:conclusion}.

\section{Theory}
\label{sec:theory}

Wave-driven motion contains several relevant time scales.
During the wave orbital motion, which occurs on the time scale of the wave period, a particle moves forward under the wave crest and backward under the through. Averaging over this orbital motion gives the wave-averaged Lagrangian or drift velocity $\overline{\mathbf{u}}_L$, which consists of the sum of the wave-averaged Eulerian velocity $\overline{\mathbf{u}}_E$ and the Stokes drift in the direction of the waves, given by
\begin{linenomath*}
\begin{equation}
u_{S}(z) = \omega a^2 k \frac{\cosh(2k(h+z))}{2 \sinh^2(kh)},
\label{eq:Stokes_drift}
\end{equation}
\end{linenomath*}
with the angular frequency of the wave $\omega$, the wave amplitude $a$, the wavenumber $k$, the water depth $h$ and the vertical coordinate $z$ directed upward from the unperturbed water surface. A wave-driven Eulerian-mean velocity can arise from a number of effects, such as those due to the presence of viscosity and rotation. Its time dependence can cause $\overline{\mathbf{u}}_L$ to vary over the slower timescales of, for instance, the background rotation and (viscous) dissipation. 

Several theoretical models have been developed that consider the effects of viscosity, background rotation, or both, on wave-induced drift \citep{Longuet-Higgins_1953, Phillips_1977, Hasselmann_1970, Xu_Bowen_1994, Weber_2019, Higgins_etal_2020, preprint_theory}. In \S \S  \ref{sec:theory_inviscid_non_rot}- \ref{sec:theory_XB}, we will provide an overview of the relevant theoretical models. These all assume a monochromatic wave with a constant small steepness travelling in the $x$-direction and, when included, slow rotation ($2\Omega/\omega \ll 1$, with $\Omega$ the rotation rate). In theoretical models developed to describe the drift in a wave flume, such as that of \cite{Longuet-Higgins_1953}, the conservation of volume in a finite domain is enforced by imposing a zero mass flux condition, where the mass flux is defined as the depth-integrated Lagrangian-mean velocity. However, theoretical models that incorporate the effect of rotation, including for example \cite{Xu_Bowen_1994}, do not apply such a restriction, as they are typically developed to model the open ocean. To compare our experimental results with theoretical predictions, we need a model that describes the wave-induced drift in a rotating wave flume. 
Therefore, in \S \ref{sec:theory_new}, we modify previous theoretical models that include the effect of rotation by imposing a zero-flux initial condition.

\subsection{Inviscid non-rotating steady model (review)}
\label{sec:theory_inviscid_non_rot}

We first review the simplest model of drift in a wave flume, where viscosity, time variation and rotation are neglected. In the absence of an Eulerian-mean current, the drift velocity is given by the Stokes drift, resulting in a mass flux in the direction of wave propagation. However, to satisfy conservation of volume, an Eulerian return flow in the direction opposite to the direction of wave propagation must be present. For irrotational flow, we find
\begin{linenomath*}
\begin{equation}
u_{E, \mathrm{return}} = -\frac{1}{h} \int_{-h}^{0} u_S(z) \, \mathrm{d}z
\label{eq:return_current}
\end{equation}
\end{linenomath*}
in the $x$-direction. 
Adding this return flow to the Stokes drift leads to a zero net mass flux.
The Lagrangian-mean velocity,  
\begin{linenomath*}
\begin{equation}
\overline{u}_{L}(z) = u_S(z) + u_{E, \mathrm{return}},
\label{eq:Stokes_with_return}
\end{equation}
\end{linenomath*}
then satisfies volume conservation in a finite domain. For completeness, we note that a return flow can arise not only due to the finite domain of a wave flume, but also due to the spatial variation in the amplitude of a wave group \citep{Longuet-Higgins_Stewart_1962, Calvert_etal_2019, vandenBremer_etal_2019}, which is different in finite depth and not considered here.

\subsection{Viscous non-rotating steady model (review)}
\label{sec:theory_LH}

\cite{Longuet-Higgins_1953} investigated the effect of viscosity on wave-driven transport in a non-rotating frame. He showed that viscosity can influence the drift velocity over the entire water column. Initially, the motion in the interior of the fluid is irrotational, and the Lagrangian-mean velocity is given by the Stokes drift. At later times, vorticity penetrates the interior of the fluid in one of two ways. In what \cite{Longuet-Higgins_1953} calls the convection solution, the vorticity generated at the wavemaker or beach is advected into the interior with the drift velocity, which is also referred to as the mass-transport velocity. Due to the unknown boundary conditions at the wavemaker and beach, \cite{Longuet-Higgins_1953} does not provide an expression for the convection solution and notes that the velocity might be unstable. In the conduction solution, vorticity diffuses inwards vertically from the two (viscous) wave boundary layers at the free surface and the bottom until a steady state is reached, given by 
\begin{linenomath*}
\begin{align}
\begin{split}
\overline{u}_{L}(z) = 
    \frac{1}{2} u_{S}(z = -h) \biggl[\begin{aligned}[t] 
        &3 + \frac{3}{2}\left(\frac{\sinh(2kh)}{kh} + 3 \right)\left(\frac{z^2}{h^2} - 1 \right) \\
        &+ kh\sinh(2kh)\left(1 + 4 \frac{z}{h} + 3 \frac{z^2}{h^2} \right) \\
        &+ 2\cosh(2k(h+z)) \biggr] 
        \end{aligned}
\label{eq:LH}
\end{split}
\end{align}
\end{linenomath*}
in the interior, where a zero flux condition has been applied \citep{Longuet-Higgins_1953, Unluata_Mei_1970}. This conduction solution is only valid for small wave amplitudes, such that $a \ll \delta_v$, where $\delta_\nu = \sqrt{2\nu/\omega}$ is the thickness of the boundary layer and $\nu$ is the (eddy) viscosity. When, on the other hand, $a \gg \delta_v$, which is typically the case in laboratory experiments, the motion is governed by the convection of vorticity from the wavemaker and beach. 

The effect of viscosity on the flow in the interior can be captured through two boundary conditions, consisting of a stress just below the surface and a streaming velocity in the direction of the waves just above the bottom, which are given by 
\begin{linenomath*}
\begin{alignat}{3}
\label{eq:top_bc_Lagrangian}
\partial_z \overline{u}_{L}(z) &= 2 \, \partial_z u_{S}(z) \qquad && \text{ at } z = \eta - \delta_\nu \approx 0, \\
\label{eq:bottom_bc_Lagrangian}
\overline{u}_{L}(z) &= \frac{5}{2} u_{S}(z) \qquad && \text{ at } z = -h + \delta_\nu \approx -h,
\end{alignat}
\end{linenomath*}
where $\eta$ is the free surface elevation \citep{Longuet-Higgins_1953}. The velocity inside the bottom boundary layer is \citep{Phillips_1977}
\begin{linenomath*}
\begin{equation}
\overline{u}_{L, \, \text{bottom}}(z) = 
    \frac{5}{2} u_{S}(z = -h) + B(\gamma z'), 
\label{eq:bottom}
\end{equation}
\end{linenomath*}
with
\begin{linenomath*}
\begin{align}
\begin{split}
B(\gamma z') = \begin{aligned}[t]
    & \frac{1}{2} u_{S}(z = -h) \Bigl[e^{-2\gamma z'} \begin{aligned}[t] 
            &- 2 \left(\gamma z' + 2\right)e^{-\gamma z'}\cos(\gamma z') \\
            & - 2 \left(\gamma z' - 1 \right)e^{-\gamma z'}\sin(\gamma z') \Bigr],
            \end{aligned}
\end{aligned}
\label{eq:B}
\end{split}
\end{align}
\end{linenomath*}
where $z' = z + h$ is the distance above the bottom and $\gamma = 1/\delta_\nu$. 
Outside the bottom boundary layer, $B(\gamma z')$ vanishes, and $\overline{u}_{L, \, \text{bottom}}$ reduces to the streaming condition (\ref{eq:bottom_bc_Lagrangian}).

\subsection{Viscous rotating steady model (review)}
\label{sec:theory_XB}

Neglecting all time dependence in the Lagrangian-mean velocity (steady) and assuming an infinitely large spatial domain, \cite{Xu_Bowen_1994} studied the combined effect of viscosity and rotation (in finite water depth). They applied the stress boundary condition (\ref{eq:top_bc_Lagrangian}) at the surface and a no-slip boundary condition at the bottom. Solving for the flow in both the interior and the bottom boundary layer then gives
\begin{linenomath*}
\begin{equation}
\overline{\overline{U}}_{L}(z) = 
    \overline{\overline{U}}_{L, \, \text{steady}}(z) + B(\gamma z'), 
\label{eq:Xu_Bowen}
\end{equation}
\end{linenomath*}
with the steady solution in the interior
\begin{linenomath*}
\begin{align}
\begin{split}
\overline{\overline{U}}_{L, \, \text{steady}}(z) = \Biggl[\begin{aligned}[t]
    &\frac{\tanh(2kh)}{\sqrt{2i\mbox{\textit{Ek}}^{-1}}}  \frac{\sinh\Bigl(2kh\sqrt{2i\mbox{\textit{Ek}}^{-1}}\,(1+z/h)\Bigr)}{\cosh\Bigl(2kh\sqrt{2i\mbox{\textit{Ek}}^{-1}}\Bigr)} \left(1 - \frac{2i\mbox{\textit{Ek}}^{-1}}{1 - 2i\mbox{\textit{Ek}}^{-1}}\right) \\
    &+ \frac{1}{\cosh(2kh)} \frac{\cosh\Bigl(2kh\sqrt{2i\mbox{\textit{Ek}}^{-1}}\,z/h\Bigr)}{\cosh\Bigl(2kh\sqrt{2i\mbox{\textit{Ek}}^{-1}}\Bigr)} \left(\frac{3}{2} - \frac{2i\mbox{\textit{Ek}}^{-1}}{1 - 2i\mbox{\textit{Ek}}^{-1}}\right) \\
    &+ \frac{\cosh\left(2kh(1+z/h)\right)}{\cosh(2kh)}\frac{1}{1 - 2i\mbox{\textit{Ek}}^{-1}} \Biggr] u_S(z=0),
    \end{aligned}
\label{eq:steady_solution}
\end{split}
\end{align}
\end{linenomath*}
where $\overline{\overline{\{\}}}$ denotes the average over both the wave and inertial periods and $B(\gamma z')$ is given by (\ref{eq:B}). We use the complex notation $U_{L} = u_{L} + i v_{L}$, with $u$ the velocity in the $x$-direction and $v$ the velocity in the $y$-direction. The relative importance of rotation and viscosity on wave-induced drift is characterised by the (inverse) wave Ekman number \citep{Huang_1979, Mol_2025, preprint_theory}
\begin{linenomath*}
\begin{equation}
\textit{Ek}^{-1} = \frac{\delta_S^2}{\delta_{E}^2} = \frac{\Omega}{4\nu k^2}, 
\end{equation}
\end{linenomath*}
with the Stokes depth $\delta_{S} = 1/(2k)$, the Ekman depth $\delta_E = \sqrt{2\nu/f}$ and the Coriolis parameter $f=2\Omega$ with $\Omega$ the angular velocity of the reference frame. In the derivation of (\ref{eq:Xu_Bowen}), no restrictions were imposed on the net mass flux. Outside the bottom boundary layer, but close to the bottom, (\ref{eq:Xu_Bowen}) satisfies the streaming condition (\ref{eq:bottom_bc_Lagrangian}) derived by \cite{Longuet-Higgins_1953}.

\subsection{Modified model for unsteady drift under rotation}
\label{sec:theory_new}

To examine the time variation in the drift under rotation, the flow at $t=0$ must be specified. When considering an infinite domain, to represent the open ocean, the initial Eulerian-mean velocity is typically set to zero, such that $\overline{U}_{L}(z,t=0) = u_S(z)$ \citep{Weber_2019, Higgins_etal_2020}. In a finite domain, this initial condition requires special consideration. To ensure volume conservation in a wave flume, a depth-uniform return flow (\ref{eq:return_current}) can be added to the Stokes drift. In this section, we modify and extend previous theoretical work by incorporating this return flow into the initial condition. This results in a model that better represents the wave-induced drift in a wave flume, facilitating the comparison with the experimental results presented in \S \ref{sec:exp_rot}.

\subsubsection{Modified model: the inviscid case}
\label{sec:modified_inviscid}

Neglecting viscosity, \cite{Hasselmann_1970} investigated the time variation of the drift on inertial timescales by solving
\begin{linenomath*}
\begin{equation}
\label{eq:inviscid_eq}
(\partial_t + if) \overline{U}_{E}(z,t) = -if u_{S}(z).
\end{equation}
\end{linenomath*}
The resulting solution depends on the initial condition, although this dependence is not specified by \cite{Hasselmann_1970}. As in many open-ocean models, \cite{Hasselmann_1970} only explicitly considered the case $\overline{U}_{E}(z,t=0) = 0$. If we instead require 
\begin{linenomath*}
\begin{equation}
\overline{U}_{E}(z,t=0) = u_{E, \text{return}}
\end{equation}
\end{linenomath*}
to satisfy volume conservation in the wave flume, we find that
\begin{linenomath*}
\begin{equation}
\label{eq:modified_inviscid}
\overline{U}_{L}(z,t) = e^{-ift} \left[u_{S}(z) + u_{E, \text{return}}\right],
\end{equation}
\end{linenomath*}
which oscillates between $\pm \left[u_{S}(z) + u_{E, \text{return}}\right]$ in both the $x$- and $y$-direction. Averaging over the inertial oscillations leads to a zero net drift. For $u_{E,\text{return}} = 0$, (\ref{eq:modified_inviscid}) reduces to the unmodified inviscid theory of \cite{Hasselmann_1970}, which predicts an oscillation between $\pm u_{S}(z)$. 

\subsubsection{Modified model: the viscous case}
\label{sec:modified_viscid}

For water of finite depth, \cite{preprint_theory} derived a solution for the unsteady drift induced by a suddenly imposed constant wave field, which includes the effect of viscosity \citep[see also][]{Xu_Bowen_1994}. However, this theory was designed to model the open ocean and therefore assumed a zero initial Eulerian-mean velocity. Here, we follow the method of \cite{preprint_theory}, which is based on the approach by \cite{Higgins_etal_2020}, to derive a modified theory for the wave-induced drift in a wave flume, where we use a different initial condition to better represent the situation in the finite domain. 

The wave-averaged equations for the unsteady Eulerian-mean velocity in the interior are \citep{Longuet-Higgins_1953, Hasselmann_1970, Xu_Bowen_1994, Higgins_etal_2020, preprint_theory}
\begin{linenomath*}
\begin{alignat}{3}
\label{eq:wave_averaged_eq}
(\partial_t + if -\nu \partial^2_z) \overline{U}_{E}(z,t) &= -if u_{S}(z), \\
\label{eq:top_bc}
\partial_z \overline{U}_{E}(z,t) &= \partial_z u_{S}(z) \qquad && \text{ at } z = \eta - \delta_\nu \approx 0, \\
\label{eq:bottom_bc}
\overline{U}_{E}(z,t) &= \frac{3}{2} u_{S}(z) \qquad && \text{ at } z = -h + \delta_\nu \approx -h,
\end{alignat}
\end{linenomath*}
where (\ref{eq:top_bc}) and (\ref{eq:bottom_bc}) are the boundary conditions found by \cite{Longuet-Higgins_1953}. For $\nu = 0$,  (\ref{eq:wave_averaged_eq}) reduces to the inviscid equation (\ref{eq:inviscid_eq}) solved by \cite{Hasselmann_1970}. 
To satisfy conservation of volume in the finite domain of a wave flume (at least initially), we apply the initial condition
\begin{linenomath*}
\begin{equation}
\overline{U}_{E}(z,t=0) = u_{E, \text{return}},
\end{equation}
\end{linenomath*}
where $u_{E, \text{return}}$ is given by \eqref{eq:return_current}. Using Laplace transforms (see the supplementary material for details) yields
\begin{linenomath*}
\begin{align}
\begin{split}
\overline{U}_{L}(z, t) =  \begin{aligned}[t]
    & e^{-ift}\sum_{n=0}^\infty \begin{aligned}[t]
        & e^{-\left(n+\frac{1}{2}\right)^2\pi^2 ft/\left(2\hspace{0.8pt}\textit{Ek}^{-1}(2kh)^2\right)} \\
        & \; \times \left[\mathcal{F}_{n} \, u_S(z=0) + \frac{2 \, u_{E, \text{return}}}{(-1)^n (n + \frac{1}{2})\pi} \right] \cos\left(\Bigl(n+\frac{1}{2}\Bigr)\pi \frac{z}{h}\right) 
        \end{aligned} \\[0.5em]
    &+ \overline{\overline{U}}_{L, \, \text{steady}}(z),
    \end{aligned}
\label{eq:modified_viscid}
\end{split}
\end{align}
\end{linenomath*}
with
\begin{linenomath*}
\begin{align}
\begin{split}
\mathcal{F}_{n} = \begin{aligned}[t]
    & \frac{1}{1 + \left(n+\frac{1}{2}\right)^2\pi^2 /\left(2 i\hspace{0.8pt}\textit{Ek}^{-1}(2kh)^2\right) } \\
    & \quad \times \Biggr[ \begin{aligned}[t]
        & \frac{-2}{2i\mbox{\textit{Ek}}^{-1}(2kh)^2} \Biggl(\begin{aligned}[t]
            & 2kh \tanh(2kh) +\frac{3}{2}\frac{(-1)^n \left(n+\frac{1}{2}\right)\pi}{\cosh(2kh)}\Biggr) \\
            \end{aligned} \\
        &+ \frac{2}{\left(n+\frac{1}{2}\right)^2\pi^2 + (2kh)^2}  \Biggl(\begin{aligned}[t]
            & 2kh \tanh(2kh) + \frac{(-1)^n \left(n+\frac{1}{2}\right)\pi}{\cosh(2kh)}\Biggr) \Biggr],
            \end{aligned} \\
        \end{aligned}
    \end{aligned}
\label{eq:F_const}
\end{split}
\end{align}
\end{linenomath*}
and $\overline{\overline{U}}_{L, \, \text{steady}}(z)$ is given by (\ref{eq:steady_solution}). The solution contains a time independent part and a transient part consisting of an inertial oscillation subjected to (viscous) attenuation. For $u_{E,\text{return}} = 0$, the solution reduces to the unmodified viscous theory presented by \cite{preprint_theory}, which was derived for an infinite domain.

We note that we only modify the initial condition and do not impose any constraint on the net mass flux at later times. Once the Eulerian-mean flow due to rotation has developed, there is no a priori reason for the conservation of volume to be satisfied by a depth-uniform two-dimensional return flow in the direction opposite to wave propagation. Instead, volume conservation may be achieved through a more complex three-dimensional circulation.

\section{Experimental methodology}
\label{sec:method}

\subsection{Experimental setup and parameter space}

\begin{figure}
    \centerline{\includegraphics[width=\textwidth]{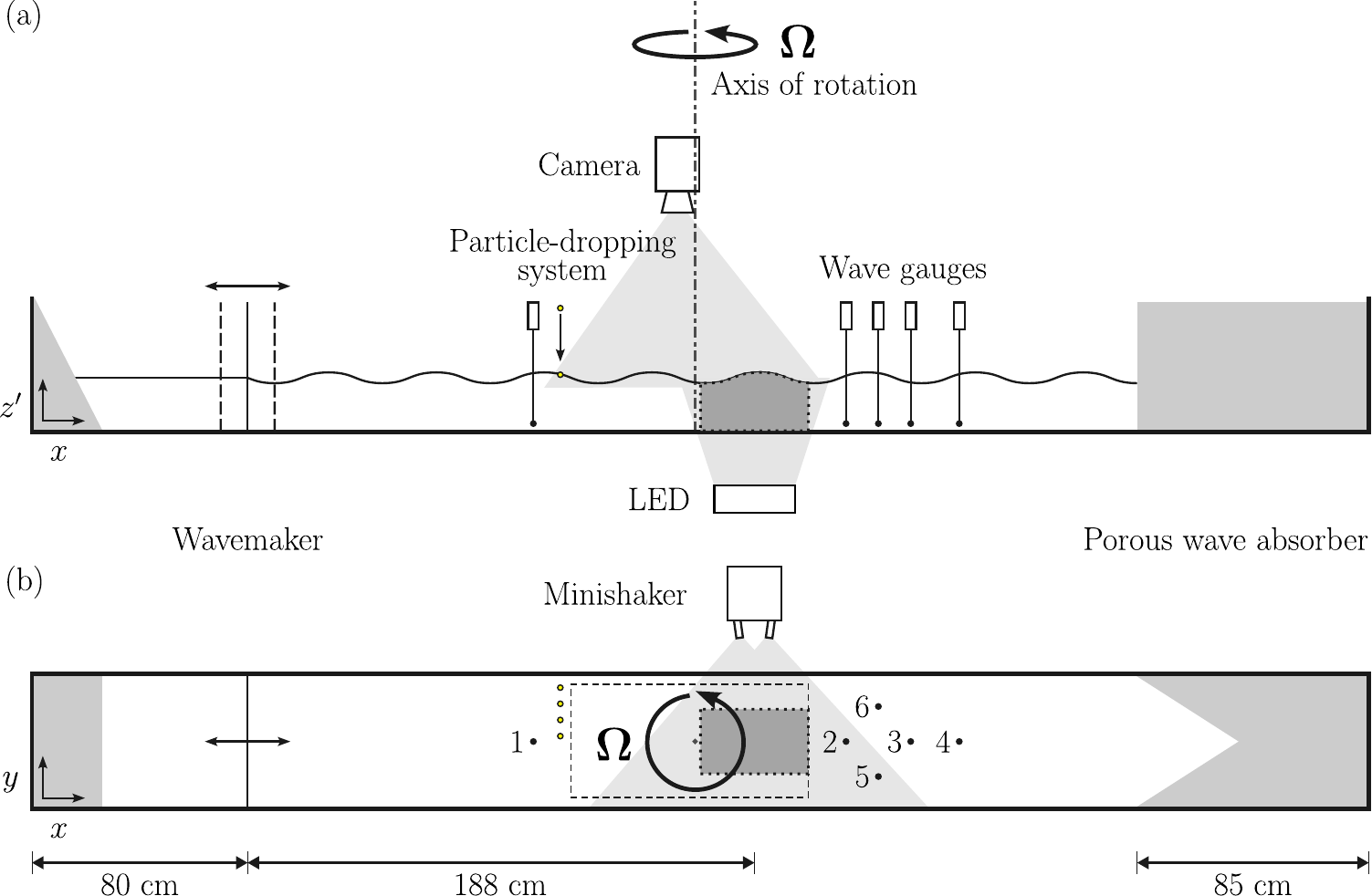}}
  \caption{Side view (a) and top view (b) of the experimental setup placed on the rotating table. The dashed rectangle indicates the region of interest where the surface drifter particles are tracked. The dotted lines around the shaded area indicate the 3D PTV measurement volume. The positions of the wave gauges are marked with numbered black dots and the particle-dropping locations of the surface drifter particles are shown with yellow dots.}
\label{fig:setup}
\end{figure}

Experiments were carried out in the rotating facility of the newly-built Delta Transport Processes Laboratory (DTP-Lab) at Delft University of Technology, the Netherlands \citep[for details on the DTP-Lab, see][]{Bayle_etal_2025}. The setup consist of a 5 m long wave flume placed on top of a turntable with a diameter of 4.4 m (figure \ref{fig:setup}). The flume is 0.5 m wide and filled to a water depth $h=0.18$ m. The sidewalls and bottom of the flume are made of laminated glass, providing full optical access to the measurement volume in the centre of the flume. Regular waves are generated by a wet-back piston-type wavemaker. On the other end of the flume, a porous wave absorber made out of plastic foam is placed to minimize reflections. Additionally, a similar absorber is placed behind the wavemaker. The surface elevation is measured by six resistance-type wave gauges. 

Three-dimensional Particle Tracking Velocimetry (3D PTV) is used to measure the velocity field in a volume encompassing the full water depth. This is done with a ``Minishaker 2M'' from LaVision, which consists of four cameras with a resolution of $1936 \times 1216$ pixels aligned at fixed distances and angles in a single housing. The Minishaker is placed on the side of the flume with approximately 48.5 cm between the centre of the measurement volume (middle of the flume width) and the 8 mm lenses. Two LED boxes (LaVision LED-Flashlight 300 blue, with a peak wavelength of 451 nm) are placed 27 cm below the flume and illuminate the seeding particles in the measurement volume, which has a length of 40 cm, a width of 24 cm and extends through the entire water depth. To minimize the effect of reflections from the glass bottom and side walls of the flume, as well as from the water surface, fluorescent neutrally buoyant tracer particles (Cospheric 125-150 $\mu$m orange Polyethylene Microspheres, density 0.99 g/cm$^3$ - 1.01 g/cm$^3$) are used together with a filter (610 nm long-pass filter, purchased from LaVision) on the Minishaker lenses. The flume is covered with curtains during measurements with the Minishaker to further increase the signal-to-noise ratio of the recorded images.  

Additionally, surface drift measurements are conducted using the same method as described by \cite{Mol_2025}. Yellow polypropylene (density ${\sim}\hspace{1pt} 0.92$ g/cm$^3$) spherical particles with a diameter of 6 mm are dropped on the water surface by a particle-dropping system at locations with a 6 cm spacing. The positions of the surface drifter particles are recorded at 24 frames per second by a downward-looking camera with a 40 mm lens and a resolution of $3840 \times 2160$ pixels, which is mounted 2.19 m above the water surface. 

We conducted experiments for five different wave conditions with frequencies between $f_w = 1.5$ Hz and $2.0$ Hz (see table \ref{table:experiments}). This gives a relative depth $kh$ ranging from the intermediate water-depth regime ($kh = 1.7$) up to the transition to the deep-water regime ($kh = 2.9$, where $kh > 3$ is considered deep water). For each wave condition, we performed an experiment with and without rotation (of the turntable). To assess the effect of $kh$ and $\textit{Ek}^{-1}$ separately, the rotation rates are chosen such that the (inverse) wave Ekman number is constant for different values of $kh$. Additionally, we conducted two experiments where $kh$ is kept constant, but $\textit{Ek}^{-1}$ varies. For all rotation rates, $2\Omega/\omega \ll 1$, which is in line with the assumption made in many theoretical models, for example that of \cite{Xu_Bowen_1994}. 

\begin{table}
  \begin{center}
    \def~{\hphantom{0}}
    \begin{tabular}{c c c c c c c c c}
         &  & Rotation & Water & & Relative & (Inverse) wave & Relative & Number of \\[-1pt]
        Frequency & Amplitude & rate & depth & Steepness & depth & Ekman number & rotation & repeats \\
        $f_w$ (Hz)  & $a$ (mm) & $\Omega$ (rpm) & $h$ (cm) & $ka$ & $kh$ & $\textit{Ek}^{-1}$ & $2\Omega/\omega$ ($\times10^{-2}$) & \\[4pt]
        1.5 & 12.3 $\pm$ 0.3 & 0.00 & 18.0 & 0.12 & 1.7 & ~~0 & 0.0 & \\ 
        1.5 & 12.3 $\pm$ 0.4 & 0.80 & 18.0 & 0.12 & 1.7 & 225 & 1.8 & \\ 
        1.6 & 11.5 $\pm$ 0.3 & 0.00 & 18.0 & 0.12 & 1.9 & ~~0 & 0.0 & 1\\ 
        1.6 & 10.8 $\pm$ 0.2 & 0.99 & 18.0 & 0.12 & 1.9 & 225 & 2.1 & \\ 
        1.7 & 11.4 $\pm$ 0.5 & 0.00 & 18.0 & 0.14 & 2.2 & ~~0 & 0.0 & 3 \\ 
        1.7 & 11.5 $\pm$ 0.5 & 1.23 & 17.9 & 0.14 & 2.1 & 225 & 2.4 & 2 \\ 
        1.7 & 10.9 $\pm$ 0.6 & 1.64 & 17.9 & 0.13 & 2.1 & 300 & 3.2 & \\ 
        1.7 & 10.7 $\pm$ 0.7 & 2.05 & 17.8 & 0.13 & 2.1 & 375 & 4.0 & \\ 
        1.8 & 12.2 $\pm$ 1.2 & 0.00 & 18.0 & 0.16 & 2.4 & ~~0 & 0.0 & \\ 
        1.8 & 12.0 $\pm$ 1.0 & 1.51 & 17.9 & 0.16 & 2.4 & 225 & 2.8 & \\ 
        2.0 & 13.0 $\pm$ 1.0 & 0.00 & 18.0 & 0.21 & 2.9 & ~~0 & 0.0 & \\ 
        2.0 & 12.7 $\pm$ 1.3 & 2.26 & 17.8 & 0.21 & 2.9 & 225 & 3.8 & \\ 
    \end{tabular}
    \caption{Experimental conditions with associated non-dimensional parameters assuming a molecular viscosity of $\nu = 10^{-6}$ m$^2$s$^{-1}$. The wave amplitude $a$ and its standard deviation are determined by calculating the mean and standard deviation of the amplitudes measured at each of the wavegauges (see also appendix \ref{app:errors}). The wavenumber $k$ is calculated from the dispersion relation $\omega^2 = gk \tanh(kh)$, with $\omega$ the angular frequency of the wave and $g$ the gravitational acceleration. For the experiment with waves with $f_w = 1.6$ Hz and $\Omega = 0$ rpm, only the surface drifter measurements are repeated, whereas for the  experiments with waves with $f_w = 1.7$ Hz and $\Omega = 0$ rpm or $\Omega = 1.23$ rpm both the 3D PTV and surface drifter measurements are repeated.} 
  \label{table:experiments} 
  \end{center}
\end{table}

\subsection{Measurement procedure}

Rotation causes a parabolic deformation of the water surface with the minimum at the centre of rotation \citep[e.g.,][]{Monteiro_2020}. The water depth before the start of rotation was set such that the water level at the wavemaker is the same during the measurements for all experiments (see table \ref{table:experiments}). After the last disturbance (such as stirring to distribute the seeding particles), we wait 5 min before increasing the rotation rate to the desired value with an acceleration of 0.248 rpm s$^{-1}$. The adjustment of the flow to the rotating frame of reference occurs on an e-folding timescale given by the Ekman timescale $t_E = h/\sqrt{\nu \Omega}$ \citep{Greenspan_Howard_1963, Vallis_2017}. To examine this adjustment, 3D PTV measurements were taken at $t = t_E$, $2t_E$ and $4t_E$ after the start of rotation for a single experiment (with $f_w = 1.7$ Hz and $\Omega = 1.23$ rpm). Wave generation is started after a spin-up time of $5 t_E$ (between 31 and 52 min, see table \ref{table:spin-up_Rossby} in Appendix \ref{app:spin-up}). In non-rotating experiments, we instead allow the water to rest undisturbed for 20 min before starting the wavemaker. 

Two sets of experiments were conducted, one with 3D PTV using the Minishaker and one with wave gauge and surface drifter measurements, due to optical limitations and to minimise disturbance of the flow. The Minishaker recorded images at 100 Hz for a duration of 105 s with a 200 $\mu$s exposure time of the cameras and a 200 $\mu$s illumination time of the LEDs. To investigate the variation in the drift velocity on both short and long time scales (compared to the inertial period), measurements were taken 5 s before and 6, 12, 30 and 60 min after the start of the wavemaker.

After all 3D PTV measurements were completed, the curtains were removed, and the wave gauges were installed. In experiments with rotation, a video recording of the surface drifter particles was started 6, 27 and 57 min after the start of the wavemaker. During each video, eight sets of four surface drifter particles are dropped on a line on the left side of the flume (with respect to the wave direction, see figure \ref{fig:setup}) at 1 min intervals. The recording was stopped after 12 min or when all surface drifter particles were out of view. For non-rotating experiments, the surface drifter particles were dropped in sets of eight, covering the entire width of the flume. The first video recording was started 5 s before the start of wave generation and had a maximum duration of 10 min. During this recording, the first line of surface drifter particles was dropped 5 s after the start of wave generation, while subsequent lines were dropped at 1 min intervals after the start of the wavemaker. Additionally, video recordings with a maximum duration of 5 min were started 11, 29 and 59 min after the start of the wavemaker, during which four lines were dropped at 1 min intervals. The recordings were stopped after the maximum duration was reached or when all surface drifter particles were out of view. See figure \ref{fig:timeline} in Appendix \ref{app:timeline} for an overview of the timelines of the different experiments.

\subsection{Data processing}

The 3D PTV measurements taken with the Minishaker were recorded and processed with the commercial DaVis software (version 11.2.4) from LaVision. The trajectories of the seeding particles are reconstructed in the measurement volume with the Shake-The-Box method \citep{Schanz_etal_2016}. To compare with the theoretical predictions in \S \S  \ref{sec:theory_inviscid_non_rot}, \ref{sec:theory_LH} and \ref{sec:theory_new}, we need the wave-averaged velocity rather than the instantaneous particle positions as a function of time. The Lagrangian wave-averaged velocity $\overline{u}_L$ is therefore determined from particle tracks with a length of at least three wave periods. Consecutive local maxima in the $x$-position of the particle define the start and end of wave orbits. The wave-averaged Lagrangian drift velocity is then computed by averaging the velocities in each wave orbit. The corresponding mean time and position are determined by averaging over all recorded time stamps and positions within the orbit. Spurious measurements where the software allocated a vertical position to the particle above the water surface and below the bottom are excluded. To compare with the theoretical predictions for the steady drift (given in \S \ref{sec:theory_XB}), the inertially-averaged drift velocity is determined. To calculate the inertially-averaged drift velocity, the wave-averaged velocities are first binned in time using a bin size of 1 s and in depth using a bin size of 3 mm (figure \ref{fig:mean}) or 0.03 mm (figure \ref{fig:bottom}), before computing the mean over several complete inertial periods.

To validate the relation between the Lagrangian-mean and Eulerian-mean velocities (\ref{eq:Lagrangian_Eulerian}), we also determine the Eulerian-mean velocity. The instantaneous Eulerian velocity can be obtained from the particle trajectories with the Fine Scale Reconstruction (VIC\#) method in the DaVis software \citep[as shown by][]{Sellappan_etal_2020}. The wave-averaged Eulerian velocity was obtained by averaging over the velocities in each wave period. Further details can be found in Appendix \ref{app:3D_PTV}. 

The trajectories of the surface drifter particles, which were recorded with the overhead camera, were obtained by using the CSRT (Channel and Spatial Reliability Tracking) algorithm from the OpenCV Python library. Tracks shorter than 30 wave periods, as well as segments where tracking is lost, are discarded (see Appendix \ref{app:surface_drifter} for further details). The Lagrangian wave-averaged velocity is then determined within the area of interest, which is 5 cm away from the flume walls (figure \ref{fig:setup}), with the same method as for the 3D PTV measurements. 

An estimate of the measurement error in the wave-averaged velocity profiles, together with a discussion of its sources, is provided in Appendix \ref{app:errors}.

\section{Results without background rotation}
\label{sec:exp_non_rot}
We begin by examining the experimental results with no background rotation. Although the drift in the absence of rotation is not the primary focus of this paper, it serves as a reference case, and its variability over time warrants discussion. Viscosity is expected to give rise to a transition in the drift velocity, allowing two regimes to be distinguished. On short time scales, the flow is expected to remain approximately irrotational, whereas at later times viscosity is anticipated to influence the flow in the interior of the fluid. We therefore consider the drift velocity both shortly after the start of wave generation (short-time evolution with $t \lesssim 12$ s, which corresponds to $t \lesssim 24$ wave periods) and over the full duration of the experiment (long-time evolution with $t \lesssim 62$ min, which corresponds to $O(10)-O(10^3)$ wave periods).

\subsection{Short-time evolution: inviscid regime}
\begin{figure}
    \centerline{\includegraphics[width=\textwidth]{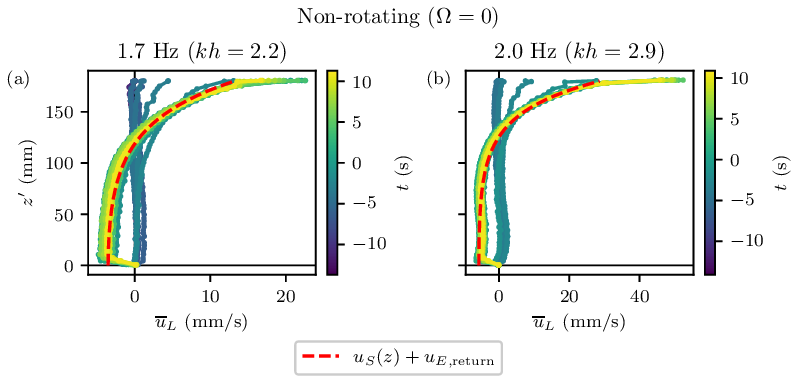}}
  \caption{The short-time evolution of the wave-averaged drift velocity in the $x$-direction $\overline{u}_L$ as a function of the distance from the bottom $z' = z + h$, where $t = 0$ marks the estimated arrival of the waves (at the end of the wave ramp-up), for waves travelling in the $x$-direction with frequencies of 1.7 Hz (a) and 2.0 Hz (b) without background rotation ($\Omega=0$). The data is binned in depth with a bin size of 3 mm and in time with a bin size of 1 s. 
  }
\label{fig:profiles_short_time_non_rot}
\end{figure} 
The wave-averaged Lagrangian velocity profiles measured with 3D PTV are shown in figure \ref{fig:profiles_short_time_non_rot} for two wave conditions without background rotation for short times ($t \lesssim 12$ s or 24 wave periods). The drift evolves from (near) zero velocities before the arrival of the waves (see also Appendix \ref{app:errors}) to a profile that is well described by the Stokes drift with a depth-uniform return flow (i.e., the irrotational solution given in \eqref{eq:Stokes_with_return}), shortly after the arrival of the waves. The return flow forms nearly instantaneously with the arrival of the Stokes drift.

While the flow in the interior is consistent with irrotational theory, larger deviations can be seen near the surface and the bottom. At the surface, we observe an enhanced drift velocity, similar to that reported by \cite{Grue_Kolaas_2017} for finite-depth waves ($kh = 0.8$, $ka = 0.18$). Between 4 s and 12 s after the arrival of the waves, the mean drift velocity near the surface is 30\% to 70\% larger than predicted by the inviscid theory (\ref{eq:Stokes_with_return}) in all experiments without rotation. This is similar but slightly less than the 90\% increase found by \cite{Grue_Kolaas_2017} for an equivalent time range. 
The drift in the bottom boundary layer is discussed in \S \ref{sec:inertially_averaged}.

\subsection{Long-time evolution: viscous regime}

\begin{figure}
    \centerline{\includegraphics[width=\textwidth]{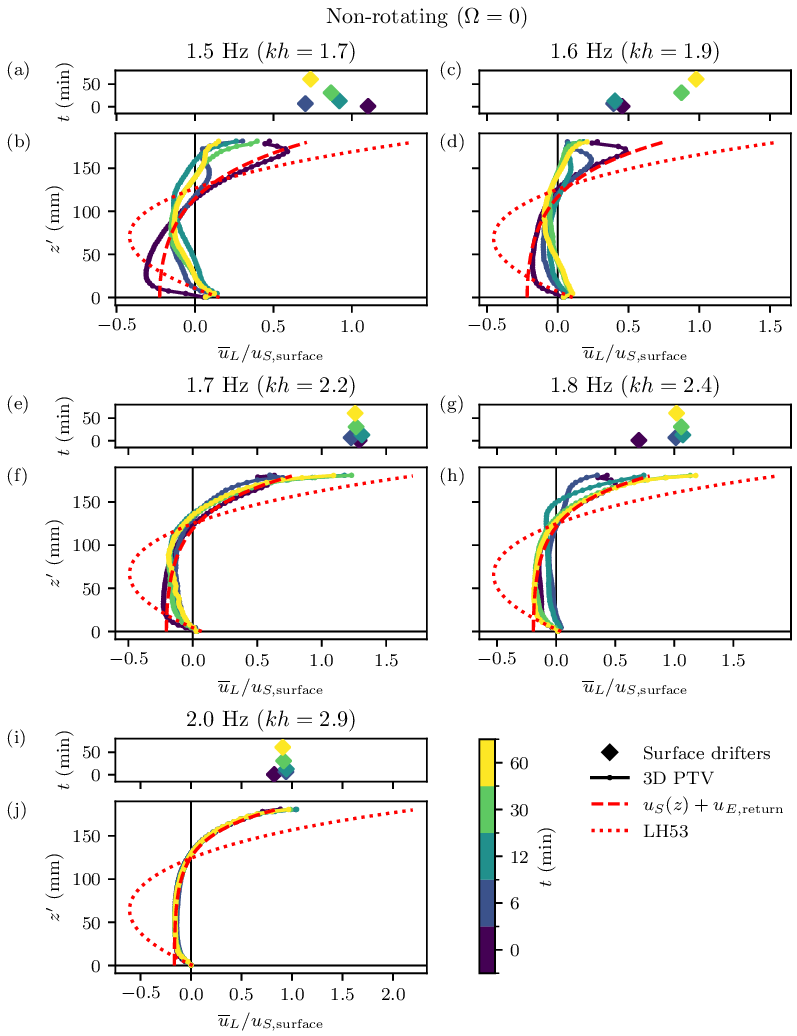}}
  \caption{The long-time evolution of the wave-averaged drift velocity in the $x$-direction $\overline{u}_L$ normalized by the magnitude of the Stokes drift at the surface $u_{S, \text{surface}} = |u_S(z=0)|$ as a function of the distance from the bottom $z' = z + h$ for different wave conditions without background rotation ($\Omega=0$). The measured wave amplitude given in table \ref{table:experiments} is used to calculate $u_{S, \text{surface}}$ for each of the wave conditions. The top panels (a, c, e, g and i) show the velocity measured with the surface drifters, while the bottom panels (b, d, f, h and j) show the velocity profile measured with 3D PTV. The dotted line shows the conduction solution by \cite{Longuet-Higgins_1953}, given by (\ref{eq:LH}) (which is known a-priori not to be applicable). The data is binned in depth with a bin size of 3 mm and averaged over the duration of each of the 3D PTV recordings conducted at time $t$ (for the measurement around $t=0$ only the data after the arrival of the waves is taken into account).}
\label{fig:long_times_non_rot}
\end{figure}

For long times, figure \ref{fig:long_times_non_rot} shows the wave-averaged drift velocity for each of the 3D PTV measurements together with the corresponding measurements from the surface drifters (see Appendix \ref{app:errors} for an estimation of the measurement error). Within each of the 3D PTV measurements (with a duration of 105 s) shown in figure \ref{fig:long_times_non_rot}, the time variation of the drift velocity is minimal, with the exception of the first measurement, in which the near-surface drift decreases during the first 1.5 min after the arrival of the waves (see Appendix \ref{app:near_surface_drift}). For the largest value of $kh$ (figure \ref{fig:long_times_non_rot}i,j), there is no significant difference between the drift profiles measured at different times, and the measurements agree well with irrotational theory (\ref{eq:Stokes_with_return}) in the interior for all time. 

On the other hand, for lower values of $kh$, substantial variations over time are observed. The deviation from irrotational theory increases with time (figure \ref{fig:long_times_non_rot}a-f), but it does not tend to the conduction solution (\ref{eq:LH}) of \cite{Longuet-Higgins_1953} (as expected). In the conduction solution, vorticity diffuses inward from the boundary layers on the viscous timescale $h^2/\nu$, which is approximately 540 min for the experiments and thus exceeds their duration. Additionally, the conduction solution is derived under the assumption of a small wave amplitude, such that $a \ll \delta_\nu$, which does not hold for our experiments, where the amplitude is of the order of 12 mm (table \ref{table:experiments}) and the (theoretically estimated) boundary layer thickness is approximately 0.4 mm, giving $a / \delta_\nu \approx 30$. Therefore, the velocity profiles do not approach the conduction solution, because its underlying assumption is not satisfied and the measurements are taken before the viscous time scale is reached. As noted by \cite{Longuet-Higgins_1953}, most experiments, including ours, fall in the convective regime ($a \gg \delta_v$), where vorticity is predominantly transported from the wavemaker and beach with the mass transport velocity. The associated time scale (for the length of the flume $L$) is of the order of 2 to 6 min, based on the Stokes drift at the surface ($t = L/u_S(z=0)$), or 14 to 22 min, based on the return flow ($t = L/u_{E, \mathrm{return}}$). The applicability of the convective solution is supported by the minimal differences observed between the velocity profiles measured after this time scale, at 30 min and 60 min. However, owing to its dependence on the boundary conditions at the wavemaker and the beach, it is not straightforward to derive an expression for the convection solution of \cite{Longuet-Higgins_1953}, preventing a direct comparison.

\section{Results with background rotation}
\label{sec:exp_rot}

\subsection{Particle trajectories}

\begin{figure}
    \centerline{\includegraphics[width=\textwidth]{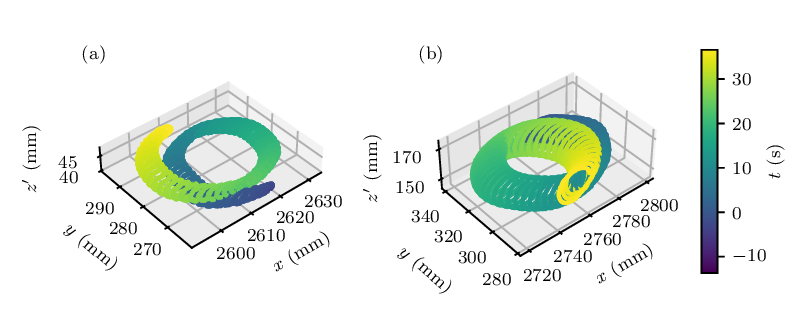}}
  \caption{Three-dimensional particle trajectories around (a) $z' = 44$ mm and (b) $z' = 156$ mm for waves travelling in the $x$-direction with a frequency of 1.7 Hz and subject to a background rotation with $\Omega = 1.23$ rpm. The trajectories are shown for the first 1.5 $T_{\text{inertial}}$, where $t = 0$ marks the estimated arrival of the waves (at the end of the wave ramp-up).}
\label{fig:trajectories}
\end{figure}

To illustrate the three-dimensionality of the particle movement under rotation, figure \ref{fig:trajectories} shows two example trajectories for waves with $f_w = 1.7$ Hz subject to a rotation rate $\Omega = 1.23$ rpm (some variability is observed across individual trajectories, but other trajectories show similar behaviour). Additionally, supplementary movie 1 shows particle trajectories in the entire measurement volume. On shorter time scales and smaller spatial scales, the particles describe wave orbital motion in the vertical plane, whereas on the time scale of rotation, the trajectories exhibit larger-scale inertial oscillations in the horizontal plane. In the bottom part of the water column (around $z' = 44$ mm, figure \ref{fig:trajectories}a), the drift is initially in the negative $x$-direction, due to the return flow (see also figure \ref{fig:profiles_short_time_non_rot}a and \ref{fig:profiles_short_time_rot}a), while closer to the surface (around $z' = 156$ mm, figure \ref{fig:trajectories}b) the drift is initially in the positive $x$-direction. At both depths, the drift veers to the right, and the trajectories form a clockwise inertial circle. During one rotation of the table, the particles describe two inertial oscillations, since the inertial period $T_{\text{inertial}} = 2\pi / (2 \Omega)$ is half of the rotation period $T_{\text{rotation}} = 2\pi / \Omega$. The frequency of rotation is much smaller than the frequency of the waves (see table \ref{table:experiments}), such that there are many wave orbits in each inertial oscillation. 

\subsection{Wave-averaged velocity profiles}  

\begin{figure}
    \centerline{\includegraphics[width=\textwidth]{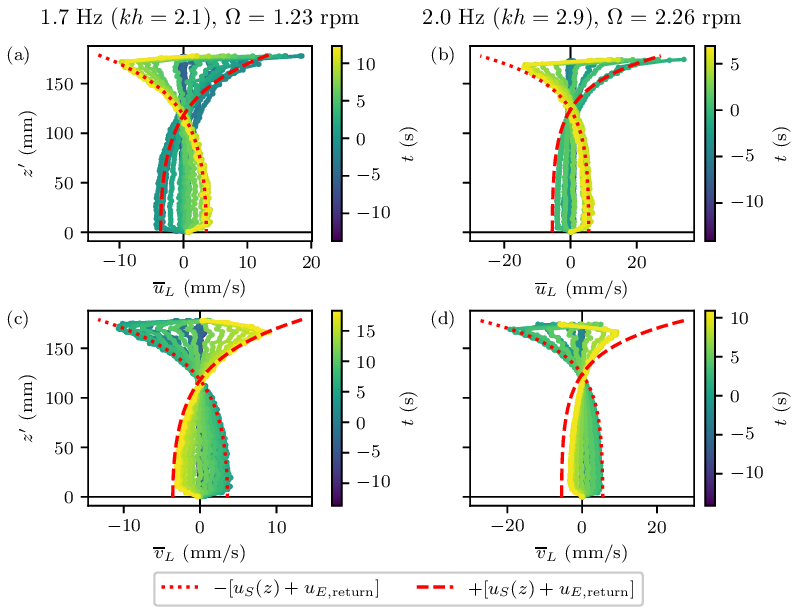}}
  \caption{The short-time evolution of the wave-averaged drift velocity as a function of the distance from the bottom $z' = z + h$, where $t = 0$ marks the estimated arrival of the waves (at the end of the wave ramp-up), for waves travelling in the $x$-direction with frequencies of 1.7 Hz (a,c) and 2.0 Hz (b,d) with background rotation ($\textit{Ek}^{-1} = 225$). The top row (a, b) shows the drift in the $x$-direction for the first $T_{\text{inertial}}/2$  and the bottom row (c, d) shows the drift in the $y$-direction for the first $3T_{\text{inertial}}/4$, where $T_{\text{inertial}} = 2\pi / (2 \Omega)$ is the inertial period. These time intervals are chosen to capture the full range of values for both velocity components. The data is binned in depth with a bin size of 3 mm and in time with a bin size of 1 s.
  }
\label{fig:profiles_short_time_rot}
\end{figure}

For short time, figure \ref{fig:profiles_short_time_rot} shows the wave-averaged velocity profiles subject to a background rotation measured with 3D PTV for two wave conditions. This figure is the equivalent of  figure \ref{fig:profiles_short_time_non_rot} for experiments with background rotation. Under rotation, $\overline{u}_L$ is initially similar to the profile without rotation and shows reasonable agreement with the Stokes drift plus a depth-uniform return flow (the inviscid or irrotational solution), in the interior (figure \ref{fig:profiles_short_time_rot}a,b). Afterwards, an Eulerian-mean velocity due to rotation develops and causes both $\overline{u}_L$ and $\overline{v}_L$ to oscillate between approximately $\pm [u_{S}(z) + u_{E, \text{return}}]$. 
These oscillating velocity profiles are consistent with the modified inviscid theory given by (\ref{eq:modified_inviscid}) illustrated by the envelope $\pm [u_{S}(z) + u_{E, \text{return}}]$ shown in figure \ref{fig:profiles_short_time_rot}. The velocity profiles deviate from inviscid theory near the surface and the bottom, where boundary layers form. 
For all other wave conditions not shown here, the equivalents of figures \ref{fig:profiles_short_time_non_rot} and \ref{fig:profiles_short_time_rot} are included in the supplementary material. 

\subsection{Inertial oscillations}

\begin{figure}
    \centerline{\includegraphics[width=\textwidth]{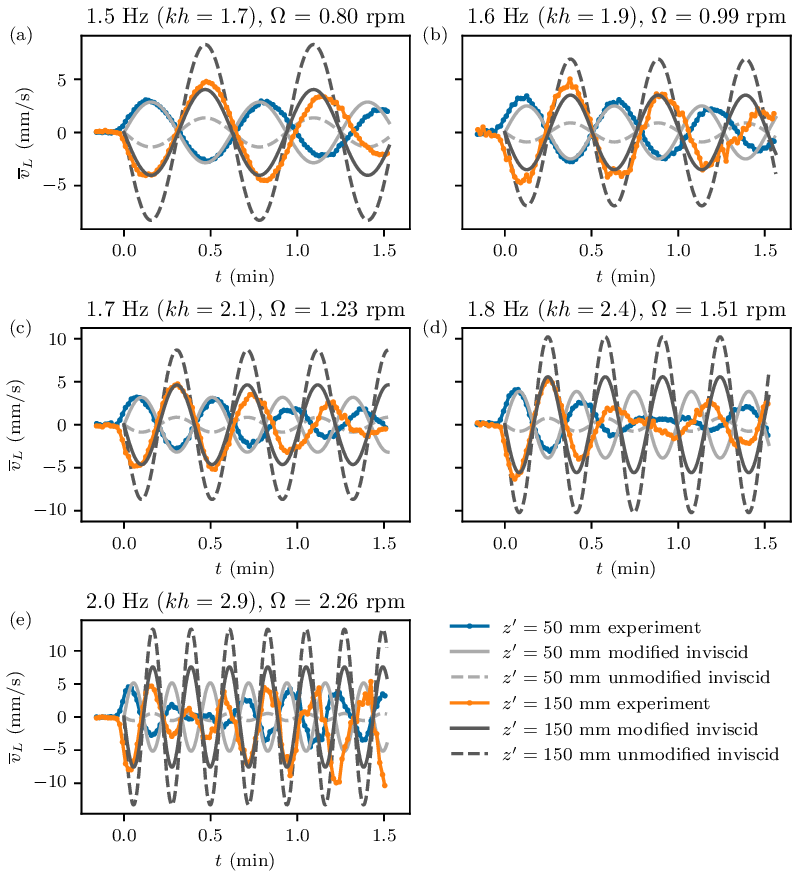}}
  \caption{The short-time evolution of the wave-averaged drift velocity in the $y$-directions $\overline{v}_L$ with background rotation ($\textit{Ek}^{-1} = 225$) for $z' = 50$ mm ($\pm 1$ mm) and $z' = 150$ mm ($\pm 1$ mm). Only the measurement around the start of wave generation is shown, where $t = 0$ marks the estimated arrival of the waves (at the end of the wave ramp-up). The solid grey lines show the theoretical prediction of the modified inviscid theory (\ref{eq:modified_inviscid}), whereas the dashed grey lines show the theoretical prediction of the unmodified inviscid theory (see \S \ref{sec:modified_inviscid}). The data is binned in depth with a bin size of 2 mm and in time with a bin size of 1 s.}
\label{fig:oscillations_t0}
\end{figure}

\begin{figure}
    \centerline{\includegraphics[width=\textwidth]{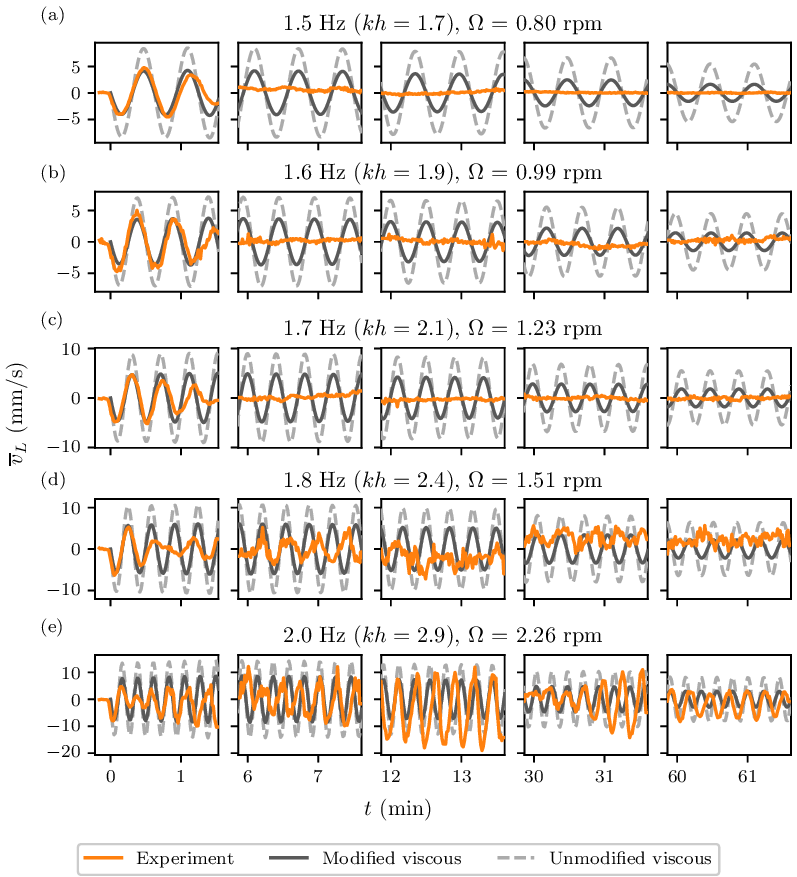}}
  \caption{The long-time evolution of the wave-averaged drift velocity in the $y$-directions $\overline{v}_L$ under rotation ($\textit{Ek}^{-1} = 225$) for $z' = 150$ mm ($\pm 1$ mm) for each of the measurements (taken at different times after the start of wave generation), where $t = 0$ marks the estimated arrival of the waves (at the end of the wave ramp-up). Each panel corresponds to a ``measurement''.
  The solid grey lines show the theoretical prediction of the modified viscous theory (\ref{eq:modified_viscid}), while the dashed grey lines show the theoretical prediction of the unmodified viscous theory (see \S \ref{sec:modified_viscid}). The data is binned in depth with a bin size of 2 mm and in time with a bin size of 1 s.}
\label{fig:oscillations_all}
\end{figure}

To compare theory and experiment, the short-time evolution of the wave-averaged velocity in the $y$-direction is shown in figure \ref{fig:oscillations_t0} for different wave conditions with rotation ($\textit{Ek}^{-1} = 225$). Results are shown for two vertical positions, $z' = 50$ mm and $z' = 150$ mm, where the velocities have opposite signs (see also figure \ref{fig:profiles_short_time_rot}c,d). Since the velocity in the $y$-direction arises solely due to rotation, we present it here, while the corresponding figure for the velocity in the $x$-direction is included in the supporting information. Because (viscous) damping is expected to play only a limited role during the short-time evolution, we compare the results in figure \ref{fig:oscillations_t0} with the unmodified and modified inviscid theories, while the long-time evolution (figure \ref{fig:oscillations_all}) is compared with the viscous theories. The unmodified inviscid theory (see \S \ref{sec:modified_inviscid}) predicts an inertial oscillation between $\pm u_{S}(z)$. While the wave-averaged velocity measured in the experiments exhibits oscillations, the amplitude predicted by the unmodified inviscid theory is considerably larger than the observed amplitude, and for $z' = 50$ mm the oscillations occur in the opposite direction. The modified inviscid theory developed in this paper, given by (\ref{eq:modified_inviscid}), accurately predicts the velocity for the first oscillation(s). Accounting for the return flow in the initial condition thus leads to a substantial improvement in the agreement between theory and experiment.

After the first oscillation(s), a phase difference arises between the observed oscillations and the predictions of both theories. The period of oscillation is larger than the inertial period for all values of $kh$ (see also figure \ref{fig:oscillations_all}), but this is most clearly seen for $kh = 1.7$ in figure \ref{fig:oscillations_t0}(a). This deviation from the inertial frequency could potentially result from a non-zero vorticity of the wave-induced flow, which is at higher order of nonlinearity than the typically second-order accurate (in steepness) theories we compare to.


On longer timescales ($\gtrsim O(10)$ rotations), the amplitude of the inertial oscillations is expected to decrease due to (viscous) dissipation. To examine this, figure \ref{fig:oscillations_all} shows $\overline{v}_L$ as a function of time at a single vertical location ($z' = 150$ mm) for all measurements conducted during the same experiments that were shown in figure \ref{fig:oscillations_t0}. For the initial inertial oscillation(s), the unmodified viscous theory (see \S \ref{sec:modified_viscid}) overpredicts the amplitude of the oscillations, whereas the modified viscous theory (\ref{eq:modified_viscid}) accurately predicts the wave-averaged velocity. This improvement in the agreement between experiment and theory obtained with the modified viscous theory is the same as that observed for the modified inviscid theory in figure \ref{fig:oscillations_t0}. For the smallest values of $kh$ (figure \ref{fig:oscillations_all}a-c), a clear decay of the inertial oscillations is observed in the experiments. The oscillations are only present in the first measurement (the leftmost column of panels) and vanish within 6 minutes (approximately 10-15 $T_{\text{inertial}}$). This decay is significantly faster than the theoretical predictions of both the unmodified and modified viscous models (assuming a molecular viscosity of $\nu = 10^{-6}$ m$^2$s$^{-1}$), which still display clear oscillations after 60 min. For the largest value of $kh$ (for which the rotation rate is the highest, figure \ref{fig:oscillations_all}e), inertial oscillations are observed in every measurement. The presence of these oscillations is in line with theory and previous deep-water experiments \citep{Mol_2025}. However, there is a large variation in the amplitude of the oscillations over time, which does not correspond to the theoretically predicted decreasing trend. Although the modified viscous theory accurately predicts the wave-averaged velocity for the initial inertial oscillation(s), both the modified and unmodified viscous theories fail to capture the subsequent evolution of the amplitude of the oscillations. 


The equivalents of figures \ref{fig:oscillations_t0} and \ref{fig:oscillations_all} are included in the supplementary materials for the other horizontal velocity component $\overline{u}_L$, as well as for other experiments not yet shown, including the repeat experiments. These figures demonstrate that the findings discussed above are repeatable and hold for both velocity components. However, the theory agrees less with $\overline{u}_L$ than with $\overline{v}_L$, since $\overline{u}_L$ increases abruptly with the arrival of the waves, whereas $\overline{v}_L$ evolves gradually on the rotational time scale and arises solely due to rotation.

\subsection{Inertially-averaged velocity profiles} 
\label{sec:inertially_averaged}

\begin{figure}
    \centerline{\includegraphics[width=\textwidth]{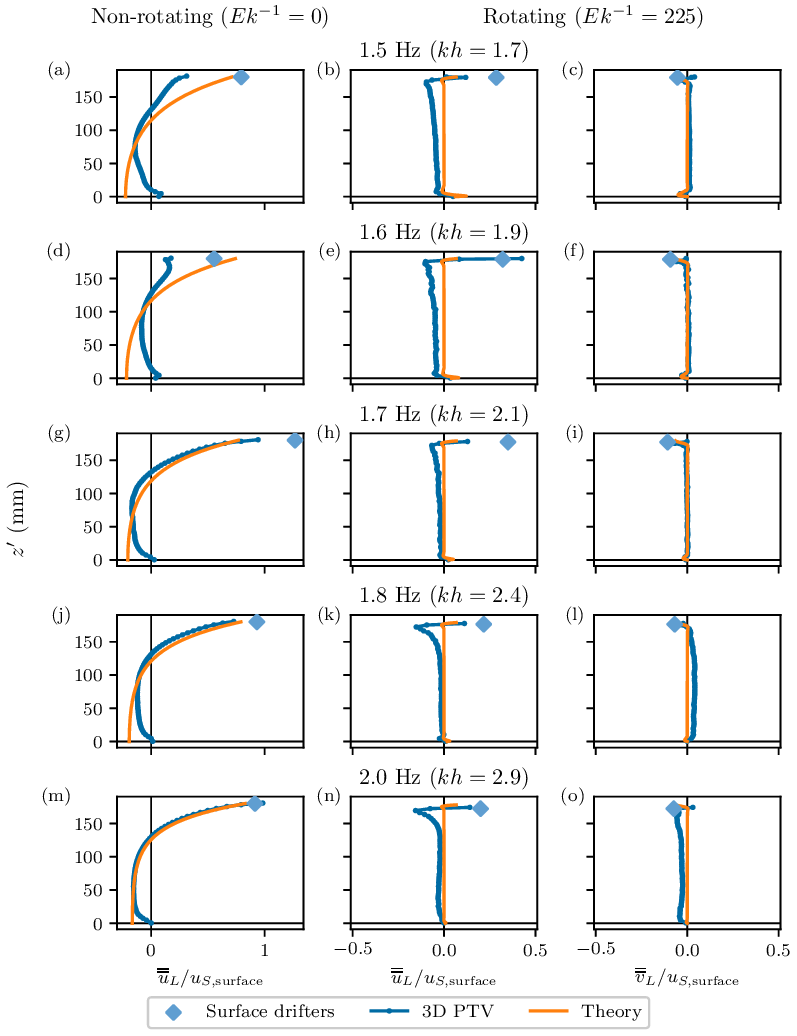}}
  \caption{The inertially-averaged drift velocity in the $x$-direction $\overline{\overline{u}}_L$ and in the $y$-direction $\overline{\overline{v}}_L$ normalized by the magnitude of the Stokes drift at the surface $u_{S, \text{surface}} = |u_S(z=0)|$ as a function of the distance from the bottom $z' = z + h$. The left column shows the drift without rotation ($\textit{Ek}^{-1} = 0$), where the theoretical prediction (orange line) is given by $u_S(z) + u_{E, \text{return}}$. The middle and right columns show the drift under rotation ($\textit{Ek}^{-1} = 225$), where the theoretical prediction (orange line) is the steady solution of \cite{Xu_Bowen_1994} given by (\ref{eq:Xu_Bowen}). The inertially-averaged drift velocity is calculated based on all measurements after the estimated arrival of waves (end of the wave ramp-up). The 3D PTV data is binned in depth with a bin size of 3 mm.}
\label{fig:mean}
\end{figure}

Averaging over an integer number of inertial periods (when $\Omega > 0$), we find the inertially-averaged velocity shown in figure \ref{fig:mean}. Without rotation, the mean velocity profiles for larger values of $kh$ (figure \ref{fig:mean}j,m) agree well with irrotational theory (\ref{eq:Stokes_with_return}) in the interior, while those for smaller values of $kh$ (Figure \ref{fig:mean}a,d) display substantial deviations, as discussed in \S \ref{sec:exp_non_rot}. The measurements with background rotation shown in figure \ref{fig:mean} are compared with the (unmodified) steady theory (\ref{eq:Xu_Bowen}) of \cite{Xu_Bowen_1994}, which does not impose any constraint on the net mass flux and is only valid outside the (viscous) surface boundary layer. Although this theory can be modified by subtracting the depth-integrated velocity, the correction is too small to be visible in figure \ref{fig:mean}. Under rotation, the mean drift is reduced to near zero over the entire water column, with the exception of the regions near to the bottom and the surface. This aligns with the prediction of the steady theory (\ref{eq:Xu_Bowen}) by \cite{Xu_Bowen_1994}, where the drift is confined to two Stokes--Ekman boundary layers, one at the surface and one at the bottom, which are expected to be small for $\textit{Ek}^{-1} = 225$. However, below the surface, the observed velocities in the $x$-direction are larger and penetrate deeper than predicted by theory (figure \ref{fig:mean}k,n). The measured depth-integrated drift is small but not exactly zero. It is unclear whether this residual transport is physically meaningful or arises, for instance, from imperfect averaging over the inertial oscillations. A three-dimensional circulation may also contribute to the net transport within the measurement volume, but cannot be resolved from measurements at a single location that does not extend across the full width of the flume. At the surface, $\overline{\overline{u}}_L > 0$ and $\overline{\overline{v}}_L < 0$, which corresponds to a non-zero mean drift at an angle to the right of the wave direction, consistent with the theoretical prediction and in line with previous experiments \citep{Mol_2025}.

\begin{figure}
    \centerline{\includegraphics[width=\textwidth]{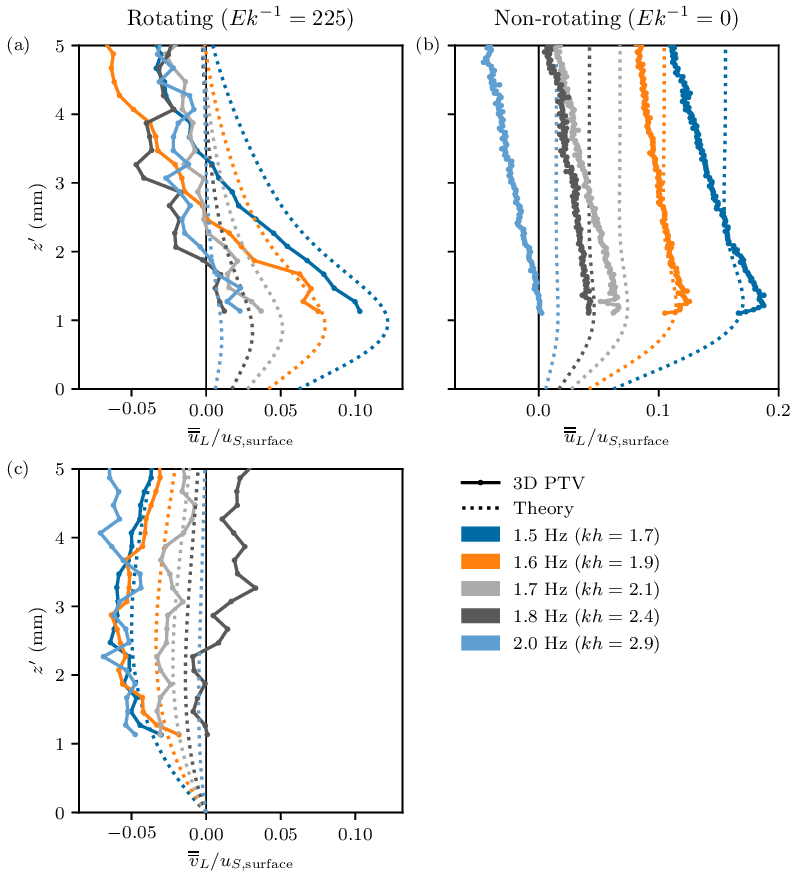}}
  \caption{The inertially-averaged drift velocity near the bottom normalized by the magnitude of the Stokes drift at the surface $u_{S, \text{surface}} = |u_S(z=0)|$. The inertially-averaged drift velocity is calculated based on the measurements taken 6, 12, 30 and 60 min after the start of wave generation. The left column (a,c) shows the drift under rotation, where the theoretical prediction (dotted lines) is the solution of \cite{Xu_Bowen_1994} given by (\ref{eq:Xu_Bowen}) and the data is binned in depth with a bin size of 0.2 mm. The right panel (b) shows the drift without rotation, where the theoretical prediction (dotted lines) is given by (\ref{eq:bottom}) and the data is binned in depth with a bin size of 0.03 mm.}
\label{fig:bottom}
\end{figure}

A close-up of the inertially-averaged velocity profiles near the bottom is shown in figure \ref{fig:bottom}, together with (\ref{eq:bottom}) and the analytical solution by \cite{Xu_Bowen_1994} (inside the boundary layer) given by (\ref{eq:Xu_Bowen}). The data from the first measurement (taken around the start of the wave generation) is excluded because the bottom boundary streaming in the non-rotating case was not fully developed yet at these early times. Both with and without a background rotation, a clear trend is observed: larger streaming velocities occur for lower values of $kh$, as expected. In general, the theoretical predictions provide a good estimate for the maximum (streaming) velocity near the bottom (figure \ref{fig:bottom}a,b). A noticeable discrepancy occurs in figure \ref{fig:bottom}(b) further away from the bottom due to the presence of the Eulerian return flow, which is not included in the analytical solution for the velocity inside the bottom boundary layer (\ref{eq:bottom}). Under rotation, both $\overline{\overline{u}}_L$ (figure \ref{fig:bottom}a) and $\overline{\overline{v}}_L$ (figure \ref{fig:bottom}c) show reasonable agreement with the solution of \cite{Xu_Bowen_1994}, which demonstrates that the bottom streaming velocity \eqref{eq:bottom_bc_Lagrangian} can serve as a suitable boundary condition for derivations of the drift under rotation. The data below $z'=1.1$ mm exhibits a dependence on the calibration used (see the supplementary materials and appendix \ref{app:3D_PTV}) and has therefore been omitted from figure \ref{fig:bottom}. Reliable measurement of the near-bottom flow would require a slightly modified configuration optimized for this small region rather than for the entire water column.

Finally, we note that the difference between the inertially-averaged Lagrangian-mean and Eulerian-mean velocities agrees well with the Stokes drift profile (see appendix \ref{app:Lagrangian_minus_Eulerian}), as expected from (\ref{eq:Lagrangian_Eulerian}). 
The Lagrangian results can therefore be translated to the Eulerian framework using the Stokes drift, even under rotation.

\section{Discussion and conclusion}
\label{sec:conclusion}

In this paper, we have examined the wave-induced drift under rotation over the entire water column using a combination of experiments and theory. Under rotation, the wave-averaged velocity in both the $x$- and $y$-direction oscillates between a profile approximated by the Stokes drift plus a depth-uniform return flow and its negative counterpart, in the interior of the fluid at early times (figure \ref{fig:profiles_short_time_rot}). Averaging over these inertial oscillations, we find a mean drift that is significantly reduced compared to the non-rotating case, approaching zero over most of the depth except near the surface and bottom. The present work thus provides the first laboratory observations of inertial oscillations within the water column and the associated reduction of the mean wave-induced drift at depth in a rotating frame.
 
Many theoretical models incorporating the effect of rotation are developed for the open ocean and assume that the Eulerian-mean velocity is initially zero, such that the drift velocity at $t=0$ consists solely of the Stokes drift \citep{Xu_Bowen_1994, Weber_2019, Higgins_etal_2020, preprint_theory}. However, in the finite domain of a wave flume, the Stokes drift is accompanied by an Eulerian return flow, which arises from conservation of volume (figure \ref{fig:profiles_short_time_non_rot}). To compare the laboratory results with theoretical predictions, we extend the inviscid model of \cite{Hasselmann_1970} and the viscous model of \cite{preprint_theory} by incorporating this effect through a modified initial condition corresponding to a depth-uniform Eulerian return flow. The modified models developed in this paper performs significantly better than the unmodified models and accurately predict the drift velocity for the first inertial oscillation(s) (figure \ref{fig:oscillations_t0} and \ref{fig:oscillations_all}). The return flow included in the modified models is therefore found to be crucial in determining the amplitude of the inertial oscillations. This is important for both laboratory experiments and real world oceans, especially in shallower coastal areas, where the Eulerian-mean undertow and other currents become significant.
There is, however, a small difference between the observed and predicted period of the oscillation. The decrease in the oscillation frequency relative to the inertial frequency may be related to a non-zero vorticity of either the wave-induced or background flow. This effect is not captured by the present theory, as the higher-order convective term is neglected \citep{Hasselmann_1970, Madsen_1978, Xu_Bowen_1994, Weber_2019, Higgins_etal_2020, preprint_theory}. Future analysis of the vorticity under rotation, along with theoretical extensions accounting for a non-zero vorticity, could help to clarify the mechanisms underlying the oscillation frequency. 

Additionally, the damping of the inertial oscillations is not well described by both the unmodified and modified viscous theory (figure \ref{fig:oscillations_all}). For the lower values of $kh$ (1.7, 1.9, and 2.1), the oscillations exhibit rapid damping, which is significantly faster than predicted. In conditions close to the deep-water regime ($kh = 2.9$), oscillations are still present after one hour (or approximately 130 rotations) in both theory and observations. However, the observed amplitude of the oscillations shows large variations over time rather than the gradual decay expected from theory. These discrepancies may be related to several aspects of the drift in a wave flume that are not yet accounted for in the present model, including the effect of the lateral boundaries, the spatial structure of the flow and the possible influence of a large-scale (three-dimensional) circulation. Their impact on the damping of inertial oscillations could be investigated in future experiments involving measurements near the side walls and at multiple positions along the length of the wave flume, as well as through numerical studies that explicitly include the boundaries. Alternatively, it is likely that the assumption of laminarity in combination with a molecular value of viscosity does not capture the vertical transport of horizontal under momentum under laboratory conditions (let alone in the field). 

Without rotation, the drift between 4 s and 12 s after the arrival of the waves exceeds the Stokes drift with a depth-uniform return flow by 30-70\% at the surface, while showing good agreement in the interior (figure \ref{fig:profiles_short_time_non_rot}). This has previously been observed by \cite{Grue_Kolaas_2017}, who report a larger drift enhancement of 90\%. On longer time scales, the velocity profiles show significant time variation, which are in line with the description of the convective solution by \cite{Longuet-Higgins_1953}, with the largest variations occurring for smaller values of $kh$ (figure \ref{fig:long_times_non_rot}). However, since no expression for the convective solution is available, a direct comparison between the theory and the measurements cannot be made. Extending the work of \cite{Longuet-Higgins_1953} by finding a specific (numerical) solution for a simplified case approximating the situation in a wave flume, 
similar to what has been considered by \cite{Wen_Liu_1994}, could improve our understanding of the observed time evolution of the wave-averaged velocity without rotation. 

Below the surface, the inertially-averaged drift in the $x$-direction is larger than expected (figure \ref{fig:mean}), which could indicate that the vertical structure of the near-surface velocities under rotation are not well captured by the constant viscosity used in the steady theory of \cite{Xu_Bowen_1994}. However, for experiments with a large value of the (inverse) wave Ekman number ($\textit{Ek}^{-1} = 225$), the predicted Ekman depth and associated Ekman spiral are small, making a comparison of the vertical structure between theory and experiment difficult. The $z$-dependence of the near surface inertially-averaged velocities could, therefore, be further investigated in future experiments at lower rotation rates, for which the Ekman depth is larger. This will help assess whether adopting a constant (molecular) viscosity provides a reasonable approximation for determining the surface Ekman spiral in wave flume experiments. For the near-surface drift in the ocean, a depth dependent eddy viscosity will likely be required to get agreement between theory and field observations, as previously shown for wind-driven Ekman spirals \citep{Lenn_Chereskin_2009}. 

Although the relative rotation rate for typical oceanic conditions (with $\textit{Ek}^{-1}$ ranging between 0 and 30) is much smaller than that of the experiments (with $\textit{Ek}^{-1} \ge 225$), the observed effects of rotation are expected to remain significant \citep{preprint_theory}. The observed importance of the return flow in determining the magnitude of the wave-averaged velocities has considerable implications for the ocean. The amplitude of wave-driven inertial oscillations is not determined solely by the Stokes drift, but also depends critically on the (non-wave-driven) background currents.





\begin{bmhead}[Acknowledgements]
We would like to thank Pieter van der Gaag, Chantal Willems, Arie van der Vlies and Arno Doorn at Delft University of Technology for their help in setting up the experiment and Alex Nila from LaVision for support with the 3D PTV system. The authors gratefully acknowledge the contributions of all those involved in the design and construction of the Delta Transport Processes Laboratory (DTP-Lab), as described in \cite{Bayle_etal_2025}. 
\end{bmhead}

\begin{bmhead}[Funding]
This research received no specific grant from any funding agency, commercial or not-for-profit sectors. 
\end{bmhead}

\begin{bmhead}[Declaration of interests]
The authors report no conflict of interest.
\end{bmhead}

\begin{bmhead}[Data availability statement]
The dataset containing the software and all processed data underlying this
publication is available at the 4TU.ResearchData repository: \\ \url{http://doi.org/10.4121/9b633496-ff67-48a3-ab7e-496b435eee17}
\end{bmhead}

\begin{bmhead}[Author ORCIDs]
J. Mol, https://orcid.org/0009-0002-0407-3074; P. M. Bayle, https://orcid.org/0000-0002-9011-7856; M. Duran-Matute, https://orcid.org/0000-0002-1340-339X; T. S. van den Bremer, https://orcid.org/0000-0001-6154-3357
\end{bmhead}

%

\begin{appen}


\section{Experimental methodology}

\subsection{Spin-up time}
\label{app:spin-up}
\begin{table}
    \begin{center}
    \begin{tabular}{c c c c}
        Rotation rate & Rotation period & Spin-up time & Rossby radius \\
        $\Omega$ (rpm) & $T$ (s) & $5 t_E$ (min) & $\mathcal{R}$ (m) \\[3pt]
        2.26 & 27 & 31 & 2.8 \\ 
        2.05 & 29 & 32 & 3.1 \\ 
        1.64 & 37 & 36 & 3.9 \\ 
        1.51 & 40 & 38 & 4.2 \\ 
        1.23 & 49 & 42 & 5.1 \\ 
        0.99 & 61 & 47 & 6.4 \\ 
        0.80 & 75 & 52 & 7.9 \\ 
    \end{tabular}
    \caption{An overview of the spin-up time and Rossby radius of deformation $\mathcal{R} = \sqrt{gh}/(2\Omega)$ for each (non-zero) rotation rate used in the experiment.}
    \label{table:spin-up_Rossby}
    \end{center}
\end{table}

The spin-up time used in the experiments is shown in table \ref{table:spin-up_Rossby} together with the Rossby radius of deformation for each of the (non-zero) rotation rates.

\subsection{Timeline}
\label{app:timeline}
\begin{figure}
    \centerline{\includegraphics[width=\textwidth]{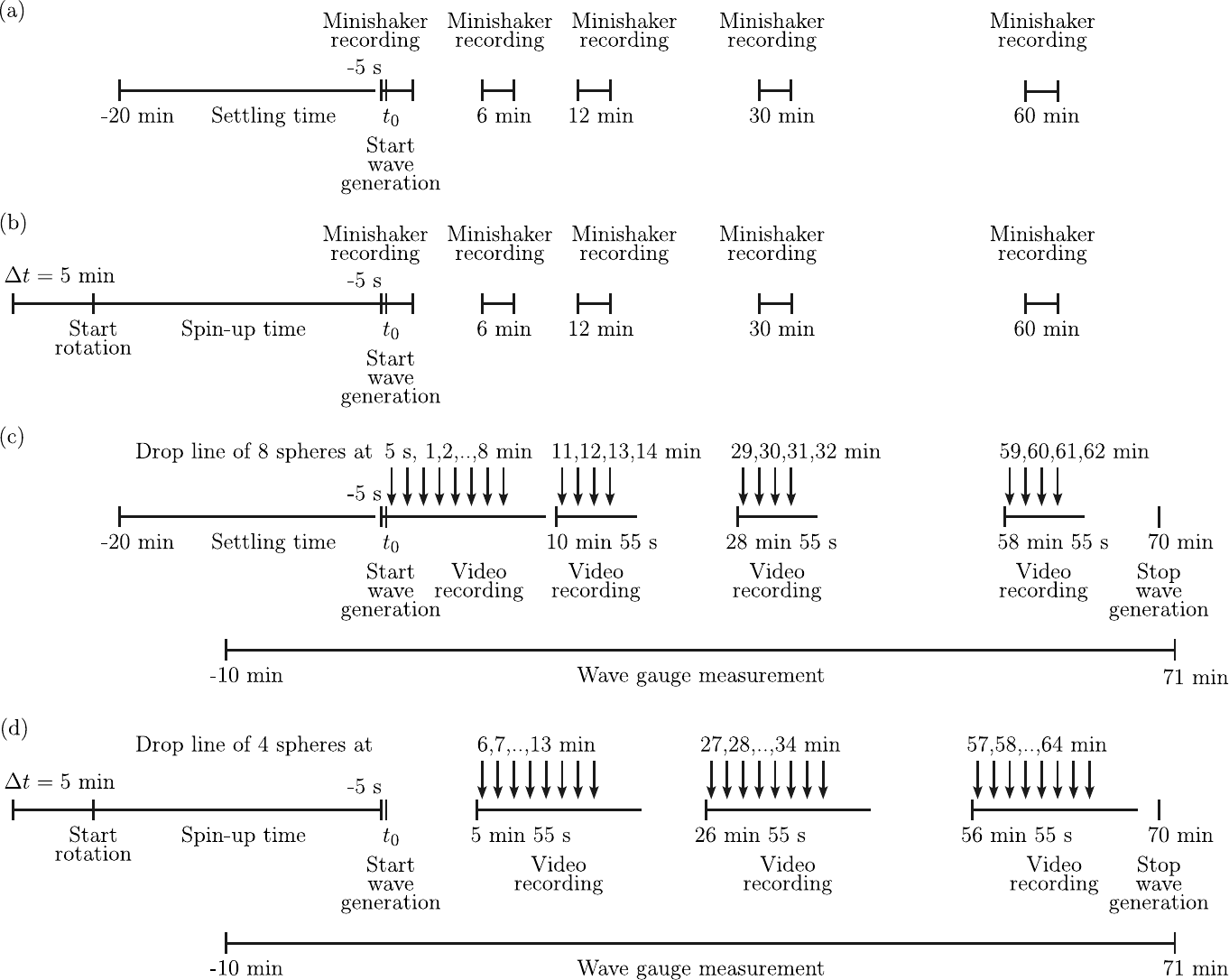}}
  \caption{Timeline for (a) 3D PTV experiments without rotation, (b) 3D PTV experiments with rotation, (c) surface drifter experiments without rotation and (d) surface drifter experiments with rotation. The arrows indicate the dropping of a line of (spherical) surface drifter particles onto the water surface.}
\label{fig:timeline}
\end{figure}

Figure \ref{fig:timeline} shows the timeline of the measurement procedure for each type of experiment.

\subsection{Minishaker 3D PTV measurement configuration}
\label{app:3D_PTV}

To accurately reconstruct particle tracks in the measurement volume the four Minishaker cameras are calibrated (with the DaVis software) using both a calibration plate and images of the seeding particles. The calibration plate (LaVision type 309-15) used for the perspective calibration contains 3.2 mm dots with a spacing of 15 mm on two different planes with a separation of 3 mm. The plate is illuminated with a diffuse light (rather than the LED boxes) and recorded at five different distances from the Minishaker. The pinhole method is used to map the pixel locations on the images of the four cameras to locations in the measurement volume. A ``Volume Self-calibration" is then conducted to further improve the calibration by using images of the seeding particles (set in motion by stirring), which are recorded and preprocessed in the same way as done for the measurements. The measurement volume is divided in $3\times3\times3$ subvolumes in the length, height and width, to allow for local differences in the volume self-calibration. The calibration of the vertical coordinate, based on the position of the calibration board relative to the bottom, is refined by assigning the high concentration of seeding particles near the bottom (due to settling) to $z' = 0$. It should be noted that the 3D PTV experiments were conducted in two parts, between which the Minishaker was repositioned, such that both parts have their own calibration. However, all experiments recorded the same measurement volume.

Images are recorded with an AOI (area of interest) selected on each of the cameras (in pixels). This removes part of the image that contains the region outside the measurement volume and allows for a longer recording time by reducing the storage required for each image. To improve the signal-to-noise ratio the images are preprocessed (in DaVis). First a temporal filter (``Subtract Time Filter") is applied, which removes the  background (minimal) intensity present on all images, resulting in bright particles on a dark background. A spatial filter (in ``Image preprocessing") is then used to smooth each image by normalizing with the local average of 15 pixels. The Shake-The-Box method is then applied to the preprocessed images. The specific settings used for Shake-The-Box are given in the supplementary material, such that they can be used as a reference for similar experiments in the future. All particle tracks with a minimum length of three wave periods are exported for further processing with Python. These trajectories are also used as input for the Fine Scale Reconstruction (VIC\#) method in DaVis. The size of the regular grid on which the Eulerian velocities are reconstructed dependents on the seeding density and therefore differs per measurement. The grid size needs to be at least one fourth of the average inter-particle distance. The smallest grid size used is 6 mm. For measurements with a lower seeding density, we use a larger grid size to stay above the minimum grid size (estimated based on the number of suspended particles detected per frame) leading to a maximum grid size of 11 mm. Further details for the Fine Scale Reconstruction (VIC\#) are given in the supplementary material.

\subsection{Surface drifter measurements}
\label{app:surface_drifter}

The video recordings of the surface drifter particles are analysed with Python, using the same method as applied by \cite{Mol_2025}. The (yellow) surface drifter particles are recognized in the recording when they are located in a $800 \times 1700$ pixels area around the ball dropping system and the detected yellow area is larger than 47.1 px$^2$. Every 2.5 s, a new search is started, after which a rectangular box of $55 \times 35$ pixels is drawn around the detected surface drifter particles. Boxes that are too close to another box (within two times the diameter of the surface drifter particles) are removed. The CSRT (Channel and Spatial Reliability Tracking) algorithm from the OpenCV Python library then tracks all surface drifter particles that are marked with a box. 

A set of images of a floating calibration chequerboard with 15 mm squares, at different positions in the field of view, is used to correct for distortion in the overhead camera. The pinhole camera method with a reference image of the calibration board is then used to map pixel locations to locations on the water surface. 

Trajectories that extend outside the region of interest (5 cm away from the sidewalls) are truncated. When trajectories get too close together (within half a box width and height) the remainder of the tracks is removed to minimize errors due to tracking boxes jumping to a different surface drifter particle. Tracks that are shorter than 30 wave periods are discarded.

\section{Measurement error}
\label{app:errors}

\begin{figure}
    \centerline{\includegraphics[width=\textwidth]{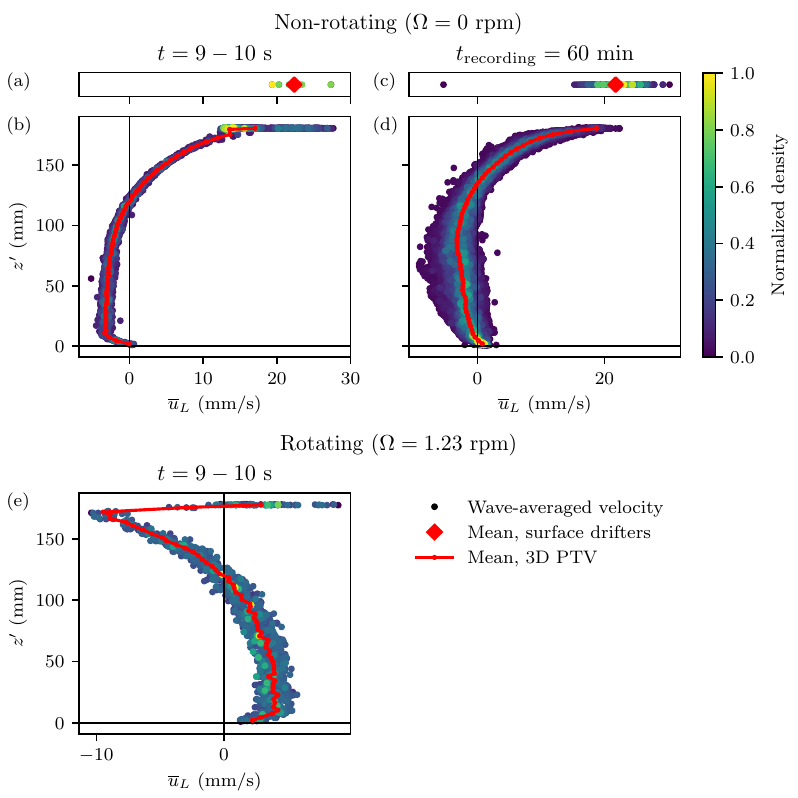}}
  \caption{The individual measurements and mean of the wave-averaged drift velocity in the $x$ direction $\overline{u}_L$ as a function of the distance from the bottom $z' = z + h$ for waves with a frequency of 1.7 Hz.
  The left column (a,b,e) shows the velocity measurements between 9 and 10 s after the estimated arrival of the waves (at the end of the wave ramp-up). The right column (c,d) shows the velocity measurements for the duration of the 3D PTV recording taken 60 min after the start of wave generation. Measurements below 1 mm are not shown. The 3D PTV data is binned in depth with a bin size of 3 mm.}
\label{fig:error}
\end{figure}

To assess the measurement error in the drift profiles, we consider the individual measurements of the wave-averaged velocity. Figure \ref{fig:error} shows the variability of individual measurements around the mean for all the data within a 1 s bin (figure \ref{fig:error}a,b,e) as well as for the complete duration of a 3D PTV recording (figure \ref{fig:error}c,d). By computing the standard deviation of the velocities within each 3 mm bin in depth, the variability can be quantified for all experiments, including those not shown in figure \ref{fig:error}. The (depth) average of the standard deviation in $\overline{u}_L$ in a 3D PTV recording lies between 0.3 mm s$^{-1}$ and 1.4 mm s$^{-1}$ (2.3\% to 7.3\% of the Stokes drift at the surface) for all experiments without a background rotation. Near the surface, the standard deviation is highest, ranging from 1.2 mm s$^{-1}$ to 5.6 mm s$^{-1}$ (7.4\% to 32.9\% of the Stokes drift at the surface) in the bin closest to the surface, when excluding the first 3D PTV recording (due to its large temporal variation near the surface, see appendix \ref{app:near_surface_drift}). For the surface drifters, comparable standard deviations are obtained over the same time intervals, ranging from 2.0 mm s$^{-1}$ to 5.5 mm s$^{-1}$ (11.5\% to 35.4\% of the Stokes drift at the surface). It should be noted that, during some of the experiments, a spatial variation in the surface drifter measurements was observed. Within a 1 s bin, the average of the standard deviation is between 0.3 mm s$^{-1}$ and 1.4 mm s$^{-1}$ (2.2\% to 6.1\% of the Stokes drift at the surface) for 3D PTV recordings without background rotation. For 3D PTV recordings with background rotation, these values are slightly larger due to the additional variation on rotational time scales. This variation results in an average standard deviation in $\overline{u}_L$ between 0.5 mm s$^{-1}$ and 3.5 mm s$^{-1}$ (3.2\% to 13.1\% of the Stokes drift at the surface) and an average standard deviation in $\overline{v}_L$ between 0.4 mm s$^{-1}$ and 4.2 mm s$^{-1}$ (2.7\% to 13.8\% of the Stokes drift at the surface), within a 1 s bin.

One of the sources of error is the variation in the wave amplitude. A slightly different (time-averaged) wave amplitude is measured at each wave gauge, resulting in a standard deviation of the mean amplitude ranging from 2\% to 10\% (see table \ref{table:experiments}). Consistent with observations by \cite{Mol_2025}, a modulation of the wave amplitude over time is observed for the experiment with the highest rotation rate (2.26 rpm).

The presence of any background motion also influences the drift velocity. Using the same processing procedure as for the calculation of the wave-averaged velocity, the magnitude of the background flow can be determined from the data recorded before the start of wave generation (with a duration of 5 s, see figure \ref{fig:timeline}). Without rotation, the magnitude of the velocity before the start of wave generation has a maximum value of 2.0 mm s$^{-1}$ (10.2\% of the Stokes drift at the surface) and a mean of 0.6 mm s$^{-1}$ (3.4\% of the Stokes drift at the surface). For experiments with rotation, we find a maximum value of 1.7 mm s$^{-1}$ (13.1\% of the Stokes drift at the surface) and a mean of 0.2 mm s$^{-1}$ (1.0\% of the Stokes drift at the surface).


In the absence of wave generation, the surface elevation exhibits oscillations at the frequency of rotation with an amplitude of $0.05 \pm 0.01$ mm, which is less than 0.5\% of the wave amplitude. This amplitude is significantly smaller than that observed in the experiments of \cite{Mol_2025}.

Additionally, rotation causes a parabolic deformation of the water surface, leading to a spatial dependence in $kh$. However, this effect is small, with a maximum variation in $kh$ of 0.13 over the entire length of the wave flume.

For each of the figures in the paper (with the exception of figure \ref{fig:trajectories}, \ref{fig:bottom} and \ref{fig:error}), the supplementary materials includes an equivalent figure for the repeat experiments and for any wave conditions not yet shown. Although some variations can be observed, these figures confirm that the findings reported in the paper also hold for the remaining experiments, including the repeats.

\section{Drift near the surface without background rotation}
\label{app:near_surface_drift}

\begin{figure}
    \centerline{\includegraphics[width=\textwidth]{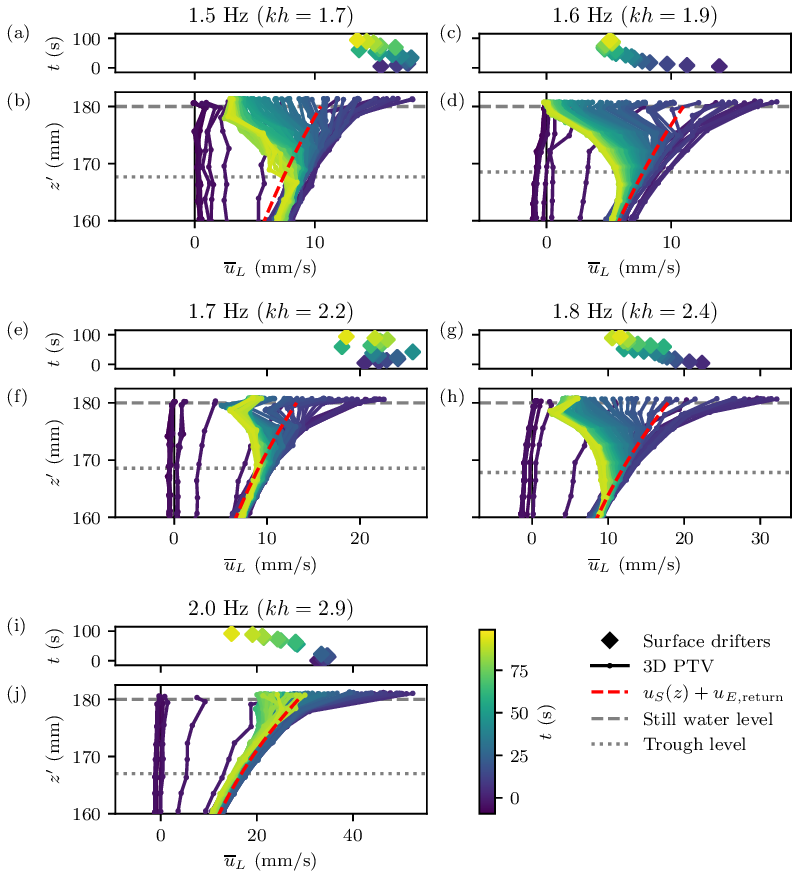}}
  \caption{The wave-averaged drift velocity near the surface at different times, where $t = 0$ marks the estimated arrival of the waves (at the end of the wave ramp-up), for different wave conditions without background rotation ($\Omega=0$). The 3D PTV data is binned in depth with a bin size of 3 mm and in time with a bin size of 1 s. The surface drifter data is binned in time with a bin size of 5 s.}
\label{fig:surface}
\end{figure}

The wave-averaged velocity near the surface is shown in figure \ref{fig:surface} as a function of time for the duration of the first 3D PTV measurement. A substantial reduction of the near-surface drift over time is observed. \cite{Ellingsen_etal_2026} also measured an Eulerian-mean flow that partially cancels the Stokes drift in the absence of rotation. Despite notable differences between their experiments and ours, such as the explicit generation of turbulence, the behaviour in figure \ref{fig:surface} may be explained by a mechanism similar to that described by \cite{Ellingsen_etal_2026}.

During a wave orbital motion, particles spend more time underneath the crest, resulting in more data points in the upper half of the orbit. Averaging the $z$-positions in the trajectory then leads to a mean above the centre of the orbit, introducing a small offset between the Lagrangian and Eulerian wave-averaged $z$-positions. 
Figure \ref{fig:surface} therefore contains (Lagrangian) measurements above the (Eulerian) still water level. 

\section{Difference between the Lagrangian-mean and Eulerian-mean velocity}
\label{app:Lagrangian_minus_Eulerian}

\begin{figure}
    \centerline{\includegraphics[width=\textwidth]{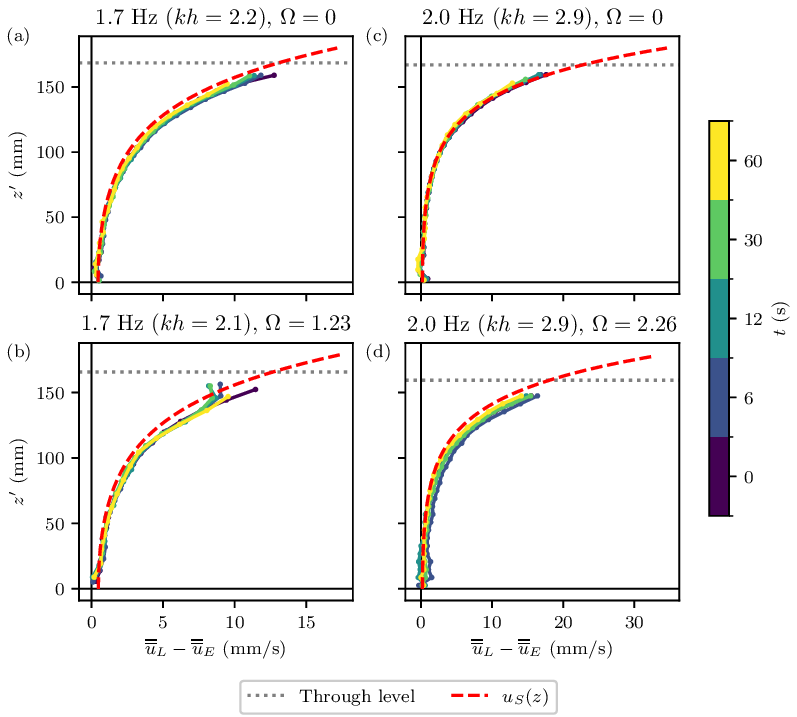}}
  \caption{
  The difference between the inertially-averaged Lagrangian-mean velocity in the $x$-direction $\overline{\overline{u}}_L$ and the inertially-averaged Eulerian-mean velocity in the $x$-direction $\overline{\overline{u}}_E$ as a function of the distance from the bottom $z' = z + h$ for measurements taken at different times $t$. The data is binned in depth with a bin size that is equal to the grid size used in the Fine Scale Reconstruction (VIC\#) and averaged over the duration of the 3D PTV recordings (after the arrival of the waves). The red dashed line shows the Stokes drift profile calculated using the wave amplitude estimated from the gauges and given in table \ref{table:experiments}. 
  }
\label{fig:Eulerian}
\end{figure}

The difference between the inertially-averaged Lagrangian-mean velocity and the inertially-averaged Eulerian-mean velocity is shown in figure \ref{fig:Eulerian} for all measurements for which the Fine Scale Reconstruction (VIC\#) has been performed. The observed agreement of $\overline{\overline{u}}_L - \overline{\overline{u}}_E$ with the Stokes drift demonstrates that, when using the Fine Scale Reconstruction method, the relation between the Lagrangian and Eulerian drift (\ref{eq:Lagrangian_Eulerian}) holds, also under rotation. The velocity profiles have a minimum bin size of 6 mm in the vertical, such that the difference between the Lagrangian-mean and Eulerian-mean $z$-positions of the measured wave-averaged velocities (see appendix \ref{app:near_surface_drift}) is negligible. The data above the trough level is omitted, as particle tracking cannot be performed in that region during part of the wave period (i.e. in air).

\end{appen}\clearpage

\bibliographystyle{jfm}
\bibliography{jfm}

\end{document}